\documentclass[10pt]{article}
\usepackage{amsmath}
\usepackage{latexsym}
\usepackage{amssymb}
\usepackage{amsfonts}
\usepackage{amsthm}
\title{DISCRETIZING MECHANICAL EQUATIONS: \\ CAUCHY VERSUS COSSERAT}
\author{J.-F. POMMARET \\ jean-francois.pommaret@wanadoo.fr \\
ORCID: 0000-0003-0907-2601}
\date{  }
\begin{document}
\maketitle

\noindent
{\bf ABSTRACT}  \\

In 1903, E. Vessiot discovered that the differential invariants of a Lie group or Lie pseudogroup of transformations of a manifold of dimension n could be considered as geometric objects satisfying nonlinear structure equations that may be of high order while involving certain constants. For infinitesimal actions, the resulting linear differential operators could thus allow to construct a finite length differential sequence along the work of M. Janet in 1920. In 1970, D.C. Spencer introduced a finite and infinitesimal version of such a sequence with only first order operators. We proved in 1983 that, with n = 3 and the group of rigid motions, the adjoint operators were providing {\it exactly} the stress and couple-stress equations introduced by the brothers E. and F. Cosserat in 1909 for studying the group foundation of elasticity theory. Such a result was in contradiction with the classical approach of A. Cauchy in which the Riemann operator is of second order. The purpose of this paper is to prove that the link existing between these two approaches is of a purely homological nature, showing thus that the elasticity complex of mechanics is not coherent at all with some recent works using the so-called BGG formalism leading to the Poincar\'{e} lemma for the exterior derivative. As a byproduct, the common secret of the Cosserat brothers, F. S. Macaulay with his inverse systems and H. Weyl with the conformal group is not the use of the exterior derivative but rather the use of the Spencer operator, contrary to the main stream of the mechanical community today. Many explicit examples are illustrating and justifying our claim. \\  \\

Cauchy equations; Maxwell equations; Cosserat couple-stress equations.  \\
Macaulay inverse systems.  \\  \\

\noindent
{\bf MSC CLASSIFICATION}  \\
13D02; 20J05; 35Q75; 53A55; 53C21; 58A32; 58J10; 74A10.  \\

\newpage

\noindent
{\bf 1) DIFFERENTIAL OPERATORS}: (JANET versus SPENCER)  \\

The purpose of this section is to recall the succession of steps leading to the definition of the Spencer operator as a general tool needed for constructing differential sequences along with the constructive methods introduced by M. Janet in 1920 [1] and used today in computer algebra through the Pommaret bases instead of Gr\"{o}bner bases. For this purpose, the main step is to explain what we shall mean by an involutive system or operator without any reference to E. Cartan. The reader may refer to the many tricky motivating examples (particularly Example 3.4) provided at the end of this paper for such a purpose. In order to justify later on the title of this paper, we may introduce the following list of famous operators and their formal adjoints: \\
\[  \fbox{  $  Cauchy = ad(Killing), Beltrami = ad(Riemann), Lanczos = ad(Banchi)   $  }  \] 
and summarize the basic elements of Riemannian geometry needed for understanding the mathematical foundations of both elasticity with the Euclidean metric in dimension $n = 2,3$ and general relativity with the Minkowski metric with $n = 4$, as follows (See [2, 3] for more details):   \\
\[ \fbox{  $  \begin{array}{ccccccccc}
 &  & n &\underset 1{\stackrel{Killing}{\longrightarrow}}& \frac{n(n+1)}{2} &\underset 2 {\stackrel{Riemann}{\longrightarrow}}& \frac{n^2(n^2-1)}{12}& \underset 1 { \stackrel{Bianchi}{\longrightarrow}}& \frac{n^2(n^2-1)(n-2)}{24}  \\
   &  &  &  &  &  & &  &  \\
  0 & \longleftarrow & n & \underset 1{ \stackrel{Cauchy}{\longleftarrow}} & \frac{n(n+1)}{2} & \underset 2{\stackrel{Beltrami}{\longleftarrow} } & \frac{n^2(n^2 - 1)}{12} & \underset 1{\stackrel{Lanczos}{\longleftarrow} }& \frac{n^2(n^2 - 1)(n - 2)}{24}  
\end{array} $  }  \]   
This framed picture illustrates the {\it Poincar\'{e} duality} between {\bf geometry} in the upper sequence (group invariance) and {\bf physics} in the lower sequence (variational calculus). The upper sequence is known but we don't know references for the lower sequence. This approach is thus contradicting the point of view adopted recently (See [4, 5, 6, 7, 8] and compare to [9, 10, 11]) but explains the confusion between stress and stress functions done by Einstein, probably following Beltrami without any quotation, on the meaning of the various vector bundles involved  because they both used the $Einstein$ operator which is self-adjoint. This result also proves that the $Cauchy$ operator (lower left) has strictly nothing to do with the $Bianchi$ operator (upper right) that you will never find in any textbook of elasticity, in particular when $n = 2$.  \\

The key tool used throughout this paper is the following differential duality picture in which $E$ is a vector bundle and $E^*$ is obtained from $E$ by inverting the transition rules for changing coordinates, exactly like $T^*$ is obtained from $T$ with standard notations and $dim(E) = dim(E^*)$:     \\
\[  \fbox{  $ \begin{array}{ccc}
E & \stackrel{{\cal{D}}}{\longrightarrow}   &  F  \\
     &   &   \\
     {\wedge}^n T^* \otimes  E^*  &  \stackrel{ad({\cal{D}})}{\longleftarrow}  &  {\wedge}^nT^* \otimes  F^*  
  \end{array}    $  }  \]
In 1970 the upper differential sequence was known but the dimensions had been obtained by E. Cartan and successors through tricky technical combinatorics arguments and I decided to become a visiting student of D. C. Spencer in Princeton University with the hope to recover these results {\it without any explicit computation}, just by {\it diagram chasing}, using purely algebraic arguments from the Spencer $\delta$-cohomology. My first book published in 1978 [12] has been fast translated into Russian while published with success and improved in [13]. Then, during twenty years, I have been teaching continuum mechanics and elasticity in French Grandes Ecoles but it is only in 1995, while providing a student exercise on the construction of a dam made with concrete (See the introduction of [14] for more details), that I understood the reason for introducing the above adjoint sequence for which I don't know any reference. Indeed, I discovered suddenly that the so-called {\it Airy} parametrization in plane elasticity was only the formal adjoint of the Riemann second order CC in elasticity, a fact totally unknown by all the other teachers. In addition, I noticed that both sequences were formally exact in the sense that each operator is generating the {\it compatibility conditions} (CC) of the preceding one, a striking fact which is not valid for all sequences. For example, with $n = 2$ independent variables and $m = 1$ unknown while using jet notations like $d_{ij}y = y_{ij}$,  the second order operator $ {\cal{D}}: y \rightarrow (P y = y_{22}, Q y = y_{12} - y_{11})$ has one second order CC ${\cal{D}}_1: (d_{12} - d_{11})P - d_{22} Q =0$, a result leading to a formally exact adjoint sequence: \\
\[  \fbox{  $  \begin{array}{ccccccccc}
  &  & 1 & \underset 2{\stackrel{{\cal{D}}}{\longrightarrow}} & 2 &  \underset 2{\stackrel{{\cal{D}}_1}{\longrightarrow}} & 1 & \longrightarrow  & 0  \\
  & & & & & & & &   \\
  0  & \longleftarrow  & 1 & \underset 2{\stackrel{ad({\cal{D}})}{\longleftarrow}} & 2 &  \underset 2{\stackrel{ ad({\cal{D}}_1)}{\longleftarrow}} & 1 &  &  
\end{array}  $  }  \]
However, again with $n = 2, m = 1$, the second order operator $ {\cal{D}}: y \rightarrow  (P y = y_{22}, Q y = y_{12} - y_2)$ has one first order CC ${\cal{D}}_1: (d_1 - 1 )P - d_2 Q =0$, a result leading to an adjoint sequence which is not formally exact at $\fbox{2}$. Indeed, multiplying on the left by a single test function $\lambda$ and integrating by parts, we get the adjoint operator $ad({\cal{D}}_1): \lambda \rightarrow  ( {\mu}^1 = d_1 \lambda + \lambda,  {\mu}^2 = - d_2 \lambda ) $ with one {\it first order} CC $d_2 {\mu}^1 + (d_1 + 1 ){\mu}^2 = 0$, However, $ad({\cal{D}})$ is the operator $({\mu}^1, {\mu}^2) \rightarrow  (d_{22} {\mu}^1 + (d_{12} + d_2) {\mu}^1 ) $ that can be factorized by $d_2$ in the following diagram: \\
\[  \fbox{  $  \begin{array}{ccccccccc}
  &  & 1 & \underset 2{\stackrel{{\cal{D}}}{\longrightarrow}} & 2 &  \underset 1{\stackrel{{\cal{D}}_1}{\longrightarrow}} & 1 & \longrightarrow  & 0  \\
  & & & & & & & &   \\
  0  & \longleftarrow  & 1 & \underset 2{\stackrel{ad({\cal{D}})}{\longleftarrow}} & \fbox{2} &  \underset 1{\stackrel{ ad({\cal{D}}_1)}{\longleftarrow}} & 1 &  &  \\
   &  &  d_2 \uparrow  \hspace{4mm}  & \underset 1{ \swarrow } & &  & &  &   \\
   &  & 1 &  &  &  &  &  & \\
   & \swarrow  &  &  &  &  &  &  &   \\
   0 &  &  &  &  &  &  &  &  
\end{array}  $  }  \]
Hence, it remains to understand why the mechanical sequence {\it and} its adjoint sequences are both formally exact, a result leading to the possibility to parametrize the $Cauchy$ operator in a coherent way with {\it differential double duality}. In fact, as we shall see in the next section, the answer has its origin in one of the most difficult theorems of {\it differential homological algebra}  saying that the {\it extension modules} $ {ext}^i(M) = {ext}^i_D(M, D)$ of a differential module or simply $D$-module $M$ defined by ${\cal{D}}$ over the ring $D$ of differential operators, used in order to measure these gaps, only depend on $M$ and not on its presentation or even on the differential resolution used in order to compute them. In particular, we have ${ext}^1(M) = t(N)$ the torsion module of the differentil module $N$ defined by $ad({\cal{D}})$. However, though this purely mathematical result is the main motivation of this paper, we shall be mainly concerned with its constructive aspect through differential sequences and Pommaret bases (The reader may find more details in [14, 15, 16]).   \\
In any effective calculation, even by means of computer algebra, the most delicate point is to check that the symbol is involutive. This can be illustrated by the following example showing how to work out the corresponding Janet tabular (See also Example 3.1). With $n = 3, m = 1$, let us consider the homogeneous second order part or {\it symbol} of the system $y_{11} = 0, y_{13} - y_1 = 0$ with general solution $y = a(x^2) x^1 e^{x^3} + b(x^2, x^3)$. First of all, we have to order the derivatives in $n = 3$ classes, namely class 1 with $(y_{11}, y_{12}, y_{13})$, class 2 with $(y_{22}, y_{23})$ and finally class 3 with the only $(y_{33})$. Following Janet, we must transform linearly the coordinates in order to have the maximum number (which is intrinsic) ${\beta = \beta}_3 = 1\leq m$ of equations of class 3, namely use the permutation $(123) \rightarrow (321)$ and get $y_{33} = 0, y_ {13} - y_3= 0$ but we have no equation of class 2 and we must make the new permutation $(123) \rightarrow (213)$ in order to obtain the maximum number $ {\beta}_2 = 1$ of equations of class 2 in the final system with ${\beta}_1 = 0$ equations of class 1 both with the Janet tabular: \\
\[  \left\{ \begin{array}{clcc}
class \,\, 3 & y_{33} & = & 0 \\
class \,\, 2 & y_{23} - y_3 & = & 0  
\end{array}  \right.
\fbox{  $  \begin{array}{ccc}
1 & 2 & 3 \\
1 & 2 & \bullet
\end{array}  $  }  \]
The symbol is now involutive if each derivative with respect to each dot does not provide new equations for the symbol and indeed we obtain $d_3 y_{23} - d_2 y_{33} = y_{233} - y_{233} = 0$. Now, the symbol being involutive, the system is formally integrable if we can extend such a checking to the full equations and indeed we have $d_3 (y_{23} - y_3) - d_2(y_3) + (y_{33}) = 0$. Accordingly {\it all} PD equations can be obtained uniquely by differentiating $y_{33} = 0$ by using only $(d_1, d_2, d_3)$ and $y_{23} - y_3= 0$ by using only $(d_1, d_2)$. By definition, a system is involutive if and only if its symbol is involutive and the full system is formally integrable in the previous way. The reader may find quite delicate situations in the Bose Example 2.2 or in the minimum parametrizations of the Cauchy equations when $n = 3$ obtained by Beltrami (1892), Maxwell (1870) and Morera (1892) in [2].  \\

\noindent
{\bf A) DIFFERENTIAL SEQUENCES}  \\

If $E$ with local coordinates $(x^i, y^k)$ is a vector bundle over the ground manifold $X$ of dimension $n$ we may introduce its $q$-jet bundle $J_q(E)$ with local coordinates $(x, y_q) = (x^i, y^k, y^k_i, y^k_{ij}, ... )$ and may use the multi-index notation $\mu = ({\mu}_1, ..., {\mu}_n), \mid \mu \mid = {\mu}_1 + ... + {\mu}_n$ while setting ${\mu} + 1_i = ({\mu}_1, ..., {\mu}_{i-1}, {\mu}_i + 1, {\mu}_{i+1} ,..., {\mu}_n)$. We may introduce on sections the operator $j_q: E \rightarrow J_q(E): f  \rightarrow j_q(f): f^k(x) \rightarrow {\partial}_{\mu} f^k(x)$ but we may also introduce sections $f_q $ of $J_q(E)$ that are transforming like $j_q(f)$ and will simply say $f_q \in J_q(E)$. A system of order $q $ on $E$ is a vector sub-bundle $R_q \subset J_q(E)$ and we may define its first prolongation $R_{q+1} = J_1(R_q) \cap J_{q+1}(E) \subset J_1(J_q(E))$. We denote by $g_q \subset S_q T^* \otimes E$ the {\it symbol} of $R_q$ as the intersection $R_q \cap S_q T^* \otimes E \subset J_q(E)$ and may introduce its purely algebraic first prolongation $g_{q+1} = R_{q+1} \cap S_{q+1} T^* \otimes E \subset J_{q+1}(E)$. In actual practice, if $f_q \in R_q$ is defined by a certain number of equations ${\Phi}^{\tau} = a^{\tau}_{\mu, k} f^k_{\mu} = 0$, then $f_{q+1} \in R_{q+1}$ is defined by the present equations and by the equations $a^{\tau}_{mu, k} f^k_{\mu + 1_i} + {\partial}_i a^{\tau}_{\mu, k} f^k_{\mu} = 0$ as functions of $x$. Hence, differentiating the previous identity at order $q$ with respect to $x^i$ and subtracting, we obtain an identity : $a^{\tau}_{\mu, k} ({\partial}_i f^k_{\mu} - f^k_{\mu + 1_i}) = 0$, a result leading to the {\it Spencer} operator on sections defined by $d:R_{q+1} \rightarrow T^* \otimes R_q: f_{q+1} \rightarrow j_1(f_q) - f_{q+1}$ which is well defined by $(d f_{q+1})^k_{\mu, i} = {\partial}_i f^k_{\mu} - f^k_{\mu + 1_i}$. We denote by $ \delta$ minus its restriction $g_{q+1} \rightarrow T^* \otimes g_q$ to the symbol $g_{q+1} = R_{q+1} \cap S_{q+1} T^* \otimes E \subset J_{q+1}(E)$.  \\
Using the standard multi-index notation $(I = (i_1 < ... < i_s), d x^I = d x^{i_1}\wedge ... \wedge d x^{i_s})$ for a basis of $s$-forms, we may then extend $d$ to an operator $
(f^k_{\nu, I} d x^I) \rightarrow  (({\partial}_i f^k_{\mu, I} - f^k_{\mu + 1_i, I})d x^i \wedge d x^I)$ or simply:  \\
\[ \fbox{ $ d:{\wedge}^s T^* \otimes  R_{q+1}  \rightarrow  {\wedge}^{s+1} T^* \otimes  R_q : \alpha \otimes f_{q+1} \rightarrow  d \alpha \otimes f_q + (-1)^s \alpha \wedge d f_{q+1} $ } \]
and we check easily that $d \circ d = 0$. The restriction of $- d$ to the symbol is the Spencer purely algebraic map $ \delta: {\wedge}^s T^* \otimes g_{q+1} \rightarrow {\wedge}^{s+1} T^* \otimes g_q$ with $\delta \circ \delta$ and to the $\delta$-sequences $ ... \stackrel{\delta}{\longrightarrow} {\wedge}^s T^* \otimes  g_{q+r} \stackrel{\delta}{\longrightarrow}  ...$ with cohomology  $H^s_{q+r}(g_q)$ which are vanishing if and only if $g_q$ is involutive [12, 13, 17].  \\

Whenever $R_q\subset J_q(E)$ is an involutive system of order $q$ on a vector bundle $E$, we may define the {\it Janet bundles} $F_r$ for $r=0,1,...,n$ by the short exact sequences:  \\
\[0 \rightarrow {\wedge}^rT^*\otimes R_q+\delta ({\wedge}^{r-1}T^*\otimes S_{q+1}T^*\otimes E)\rightarrow {\wedge}^rT^*\otimes J_q(E) \rightarrow F_r \rightarrow 0  \]
We may pick up a section of $F_r$, lift it up to a section of ${\wedge}^rT^*\otimes J_q(E)$ that we may lift up to a section of ${\wedge}^rT^*\otimes J_{q+1}(E)$ and apply $d$ in order to get a section of ${\wedge}^{r+1}T^*\otimes J_q(E) $ that we may project onto a section of $F_{r+1}$ in order to construct an operator ${\cal{D}}_{r+1}:F_r\rightarrow F_{r+1}$ generating the CC of ${\cal{D}}_r$ in the canonical {\it linear Janet sequence}:  \\
\[ \fbox{ $  0 \longrightarrow  \Theta \longrightarrow E \stackrel{\cal{D}}{\longrightarrow} F_0 \stackrel{{\cal{D}}_1}{\longrightarrow}F_1 \stackrel{{\cal{D}}_2}{\longrightarrow} ... \stackrel{{\cal{D}}_n}{\longrightarrow} F_n \longrightarrow 0 $ }   \]
If we have two involutive systems $R_q \subset {\hat{R}}_q \subset J_q(E)$, {\it the Janet sequence for} $R_q$ {\it projects onto the Janet sequence for} ${\hat{R}}_q$ and we may define inductively {\it canonical epimorphisms} $F_r \rightarrow {\hat{F}}_r \rightarrow 0$ for 
$r=0, 1,...,n$ by comparing the previous sequences for $R_q$ and ${\hat{R}}_q$.  \\ 
A similar procedure can also be obtained if we define the Spencer bundles $C_r \subset C_r(E)$ with $C_0 = R_q \subset J_q(E) = C_0(E)$ for $r=0,1,...,n$ by the short exact sequences:  \\
\[ 0 \rightarrow  \delta ({\wedge}^{r-1}T^*\otimes g_{q+1} )  \rightarrow  {\wedge}^rT^*\otimes R_q  \rightarrow  C_r  \rightarrow 0 \]
We may pick up a section of $C_r$, lift it to a section of ${\wedge}^rT^*\otimes R_q$, lift it up to a section of ${\wedge}^rT^*\otimes R_{q+1}$ and apply $d$ in order to construct a section of ${\wedge}^{r+1}\otimes R_q$ that we may project to $C_{r+1}$ in order to construct an operator $D_{r+1}:C_r \rightarrow C_{r+1}$ generating the CC of $D_r$ in the canonical {\it linear Spencer sequence} which is {\it another completely different resolution} of the set $\Theta$ of (formal) solutions of $R_q$:  \\
\[  \fbox{ $   0 \longrightarrow \Theta \stackrel{j_q}{\longrightarrow}  C_0  \stackrel{D_1}{\longrightarrow}  C_1 \stackrel{D_2}{\longrightarrow} C_2  \stackrel{D_3}{\longrightarrow} ... 
\stackrel{D_n}{\longrightarrow} C_n \longrightarrow 0     $  }  \]
However, if we have two involutive systems as above, {\it the Spencer sequence for} $R_q$ {\it is now contained into the Spencer sequence for} 
${\hat{R}}_q$ and we may construct inductively {\it canonical monomorphisms} $0\rightarrow C_r \rightarrow {\hat{C}}_r$ for $r=0,1,...,n$ by comparing the previous sequences for $R_q$ and ${\hat{R}}_q$. Similarly, the Spencer sequence for $R_q$ can be embedded in the Spencer Sequence for $J_q(E)$ which is indeed the Janet sequence for $j_q$ which projects onto the Janet sequence for ${\cal{D}}$ in the {\it Fundamental diagram I} through the inductivly defined short exact sequences $0 \rightarrow  C_r \rightarrow  C_r(E) \rightarrow F_r \rightarrow 0 $. \\
When dealing with applications, we have set $E=T$ and considered systems of finite type Lie equations determined by Lie groups of transformations and $ad({\cal{D}}_r)$ generates the CC of $ad({\cal{D}}_{r+1})$ while $D_{r+1}$ generates the CC of $D_r$. 
We have obtained in particular $C_r={\wedge}^rT^*\otimes R_q \subset {\wedge}^rT^*\otimes {\hat{R}}_q ={\hat{C}}_r$ when comparing the classical and conformal Killing systems, but {\it these bundles have never been used in physics}. Therefore, instead of the classical Killing system $R_2\subset J_2(T)$ defined by $\Omega \equiv {\cal{L}}(\xi)\omega=0$ {\it and} $\Gamma\equiv {\cal{L}}(\xi)\gamma=0$ or the conformal Killing system ${\hat{R}}_2\subset J_2(T)$ defined by $\Omega\equiv {\cal{L}}(\xi)\omega = 2\, A(x)\omega$ and ${\Gamma} \equiv {\cal{L}}(\xi)\gamma= ({\delta}^k_iA_j(x) +{\delta} ^k_j A_i(x) -{\omega}_{ij}{\omega}^{ks}A_s(x)) \in S_2T^*\otimes T$, we may introduce the {\it intermediate differential system} ${\tilde{R}}_2 \subset J_2(T)$ defined by ${\cal{L}}(\xi)\omega = 2 A\omega$ with $A=cst$ and $\Gamma \equiv {\cal{L}}(\xi)\gamma=0 $, for the {\it Weyl group} obtained by adding the only dilatation with infinitesimal generator $x^i{\partial}_i$ to the Poincar\'e group. We have $R_1\subset {\tilde{R}}_1={\hat{R}}_1$ but the strict inclusions $R_2 \subset {\tilde{R}}_2 \subset {\hat{R}}_2$ and we discover {\it exactly} the group scheme used through this paper, both with the need to {\it shift by one step to the left} the physical interpretation of the various differential sequences used. Indeed, as ${\hat{g}}_2\simeq T^*$, the first Spencer operator ${\hat{R}}_2\stackrel{D_1}{\longrightarrow} T^*\otimes {\hat{R}}_2$ is induced by the usual Spencer operator ${\hat{R}}_3 \stackrel{D}{\longrightarrow} T^*\otimes {\hat{R}}_2:(0,0,{\xi}^r_{rj},{\xi}^r_{rij}=0) \rightarrow (0,{\partial}_i0-{\xi}^r_{ri}, {\partial}_i{\xi}^r_{rj}- 0)$ and thus projects by cokernel onto the induced operator $T^* \rightarrow T^*\otimes T^*$. Composing with $\delta$, it projects therefore onto $T^*\stackrel{d}{\rightarrow} {\wedge}^2T^*:A \rightarrow dA=F$ as in EM and so on by using the fact that $D_1$ 
{\it and} $d$ {\it are both involutive}, or the composition of epimorphisms:  \\
\[ {\hat{C}}_r \rightarrow {\hat{C}}_r/{\tilde{C}}_r\simeq {\wedge}^rT^*\otimes ({\hat{R}}_2/{\tilde{R}}_2) \simeq {\wedge}^rT^*\otimes {\hat{g}}_2\simeq {\wedge}^rT^*\otimes T^*\stackrel{\delta}{\longrightarrow}{\wedge}^{r+1}T^* \]
The main result we have obtained is thus to be able to increase the order and dimension of the underlying jet bundles and groups, proving therefore that any $1$-form with value in the second order jets ${\hat{g}}_2$ ({\it elations}) of the conformal Killing system (conformal group) can be decomposed uniquely into the direct sum $(R,F)$ where $R$ is a section of the {\it Ricci bundle} $S_2T^*$ and the EM field $F$ is a section of ${\wedge}^2T^*$ thanks to the short exact sequence: $0 \rightarrow S_2 T^* \stackrel{\delta}{\rightarrow}  T^* \otimes T^* \stackrel{\delta}{\rightarrow} {\wedge}^2 T^* \rightarrow 0  $.  \\  

\noindent
{\bf B) GROUPOIDS AND ALGEBROIDS} \\ 
 
Let us now turn to the clever way proposed by Vessiot in 1903 [18]. If $X$ is a manifold of dimension $n$, $Y$ is a copy of $X$ with local coordinates $(y)$ and ${\cal{E}}=X\times Y$, we shall denote by ${\Pi}_q={\Pi}_q(X,)$ the open subfibered manifold of $J_q(X\times X)$ defined independently of the coordinate system by $det(y^k_i)\neq 0$ with {\it source projection} ${\alpha}_q:{\Pi}_q\rightarrow X:(x,y_q)\rightarrow (x)$ and {\it target projection} ${\beta}_q:{\Pi}_q\rightarrow X:(x,y_q)\rightarrow (y)$. We need a few basic definitions on {\it Lie groupoids} and {\it Lie algebroids} that will become substitutes for Lie groups and Lie algebras. The first idea is to use the chain rule for derivatives $j_q(g\circ f)=j_q(g)\circ j_q(f)$ whenever $f,g\in aut(X)$ can be composed and to replace both $j_q(f)$ and $j_q(g)$ respectively by $f_q$ and $g_q$ in order to obtain the new section $g_q\circ f_q$. Introducing another copy $Z$ of $X$ with local coordinates $(z)$ we may consider the pointwise "{\it composition} " 
\[   ((y,z,\frac{\partial z}{\partial y},...),(x,y,\frac{\partial y}{\partial x},...)\rightarrow (x,z,\frac{\partial z}{\partial y}\frac{\partial y}{\partial x},...)      \]
and also set $j_q(f)^{-1}=j_q(f^{-1})$ in order to obtain similarly an "inversion" law.\\

\noindent
{\bf Definition 1.B.1}: A fibered submanifold ${\cal{R}}_q\subset {\Pi}_q$ is called a {\it system of finite Lie equations} or a {\it Lie groupoid} of order $q$ if we have an induced {\it source projection} ${\alpha}_q:{\cal{R}}_q\rightarrow X$, {\it target projection} ${\beta}_q:{\cal{R}}_q\rightarrow X$, {\it composition} ${\gamma}_q:{\cal{R}}_q{\times}_X{\cal{R}}_q\rightarrow {\cal{R}}_q$, {\it inversion} ${\iota}_q:{\cal{R}}_q\rightarrow {\cal{R}}_q$ and {\it identity} $j_q(id)=id_q:X\rightarrow {\cal{R}}_q$. In the sequel we shall only consider {\it transitive} Lie groupoids such that the map $({\alpha}_q,{\beta}_q):{\cal{R}}_q\rightarrow X\times X $ is an epimorphism. One can prove that the new system ${\rho}_r({\cal{R}}_q)={\cal{R}}_{q+r}$ obtained by differentiating $r$ times all the defining equations of ${\cal{R}}_q$ is a Lie groupoid of order $q+r$. A Lie group of transformations $X \times G \rightarrow  X \times Y : (x, a) \rightarrow (x, y = f(x, a))$ can be considered as a Lie pseudogroup by differentiating the action law a sufficient number of times.   \\

Let us start with a Lie pseudogroup $\Gamma\subset aut(X)$ defined by a system ${\cal{R}}_q\subset {\Pi}_q$ of order $q$. Roughly speaking, if $f,g\in \Gamma\Rightarrow g\circ f, f^{-1} \in \Gamma)$ but such a definition is meaningless as it cannot be checked  in general. In all the sequel we shall suppose that the map $({\alpha}_q,{\beta}_q):{\cal{R}}_q\rightarrow X\times X:(x,y_q)\rightarrow (x,y)$ is surjective.The Lie algebra $\Theta\subset T$ of infinitesimal transformations is then obtained by linearization, setting $y=x+t\xi(x)+...$ and passing to the limit $t\rightarrow 0$ in order to obtain the linear involutive system $R_q= id^{-1}_q(V({\cal{R}}_q))\subset J_q(T)$ by reciprocal image with $\Theta=\{\xi \in T{\mid}j_q(\xi) \in R_q\}$ and  $[\Theta,\Theta]\subset \Theta$.  \\
Of course, in actual practice {\it one must use sections of} $R_q$ {\it instead of solutions} and we now prove why {\it the use of the Spencer operator becomes crucial for such a purpose}. Indeed, using the {\it algebraic bracket} $\{ j_{q+1}(\xi),j_{q+1}(\eta)\}=j_q([\xi,\eta]), \forall \xi,\eta\in T$, we may  obtain by bilinearity a {\it differential bracket} on $J_q(T)$ extending the bracket on $T$ with $d {\xi}_{q+1}=j_1({\xi}_q) - {\xi}_{q+1}= ({\partial}_i{\xi}^k_{\mu}(x) - {\xi}^k_{\mu + 1_i}(x))$:\\
\[   [{\xi}_q,{\eta}_q]=\{{\xi}_{q+1},{\eta}_{q+1}\}+i(\xi) d {\eta}_{q+1} - i(\eta) d {\xi}_{q+1}, \forall {\xi}_q,{\eta}_q\in J_q(T) \]
which does not depend on the respective lifts ${\xi}_{q+1}$ and ${\eta}_{q+1}$ of ${\xi}_q$ and ${\eta}_q$ in $J_{q+1}(T)$. This bracket on sections satisfies the Jacobi identity $ 
[{\xi}_q, [{\eta}_q, {\zeta}_q] ] + [{\eta}_q, [{\zeta}_q, {\xi}_q] ] + [ {\zeta}_q, [{\xi}_q, {\eta}_q] ] = 0$ and we set [ 12, 13]:   \\

\noindent
{\bf Definition 1.B.2}: We say that a vector subbundle $R_q\subset J_q(T)$ is a {\it system of infinitesimal Lie equations} or a {\it Lie algebroid} if $[R_q,R_q]\subset R_q$, that is to say ${\xi}_q,{\eta}_q\in R_q \Rightarrow [{\xi}_q,{\eta}_q]\in R_q$. Such a definition can be tested by means of computer algebra. \\

\noindent
{\bf Theorem 1.B.3}: The bracket is compatible with the PP procedure saying that one can find two integers $(r, s)$ such that the projection $R^{s}_{q+r}$ of $R_{q+r+s}$ in $R_{q+r}$ is formally integrable:   \\ 
\[   [R_q,R_q] \subset R_q \hspace{5mm}  \Rightarrow \hspace{5mm} [R^{(s)}_{q+r},R^{(s)}_{q+r} ] \subset  R^{(s)}_{q+r}, \forall r,s \geq 0   \]
                                                                                                                                                                                                                                          
Passing from source to target, we may prolong the infinitesimal target transformations $\eta = {\eta}^k(y) \frac{\partial}{\partial y^k}$ to the jet coordinates of order $q$ and replace the derivatives of $\eta$ by sections of $R_q(Y) $ over $Y$ in order to obtain the distribution:  \\
\[  \sharp ({\eta}_q) =  {\eta}^k(y) \frac{\partial}{\partial y^k} + ({\eta}^k_r(y) y^r_l) \frac{\partial}{\partial y^k_i} + ( {\eta}^k_{rs}(y) y^r_i y^s_j + 
{\eta}^k_r (y) y^r_{ij}) \frac{\partial}{\partial y^k_{ij} }+ ... \]
The Frobenius theorem then allows to find the generating differential invariants ${\Phi}^{\tau} (y_q) $ up to order $q$ such that ${\Phi}^{\tau}({\bar{y}}_q) = {\Phi}^{\tau}(y_q)$ whenever $\bar{y} = g(y) \in \Gamma$ acting now on $Y$ while using now $f'_q = g_q \circ f_q$. Substituting the $q$-jet ${id}_q = j_q(id)$ of the identity transformation $y = x$, Vessiot obtained the 
{\i t Lie form} of the finite transformations of $\Gamma$ as the solutions of the OD or PD equations ${\Phi}^{\tau}(y_q) = {\Phi}^{\tau}({id}_q(x)) = {\omega}^{\tau}(x)$ as the components of a {\it geometric object} of order $q$. Indeed, as any infinitesimal source transformation commutes with any infinitesimal target transformation, their respective prolongations up to order $q$ also commute. The prolongations of infinitesimal transformations exchange the differential invariants between themselves as a way to define a {\it bundle of geometric objects} or {\it natural bundle} ${\cal{F}}$ over $X$ of order $q$ with a section $\omega$. The corresponding {\it Medolaghi infinitesimal equations} can be obtained by linearization [12, 13]:  \\
\[    \fbox{   $  {\Omega}^{\tau} \equiv - L^{\tau \mu}_k {\xi}^k_{\mu} (\omega (x)) + {\xi}^r {\partial}_r {\omega}^{\tau}(x) = 0  $  }  \]

\noindent
{\bf Example 1.B.4}: With $n=1$, let us consider the Lie group of affine transformations $y=(ax+b)/(cx+d)$ as a lie pseudogroup. Differentiating three times in order to eliminate the parameters, we obtain the third order {\it Schwarzian} general OD equation ${\cal{R}}_3$ and its linearization $R_3$ over $y=x$ for the special section $\omega = 0$:  \\
\[ \fbox{  $    \Phi \equiv  \frac{y_{xxx}}{y_x} - \frac{3}{2}( \frac{y_{xx}}{y_x})^2 + {\omega}(y) (y_x)^2 = {\omega} (x)    \hspace{3mm} \Rightarrow  \hspace{3mm}  
\Omega \equiv  {\xi}_{xxx} + 2 \, {\omega}(x) {\xi}_x + {\xi} {\partial}_x {\omega}(x) = 0   $   }  \]
\[ [\xi,\eta] = (\xi {\eta}_x - \eta {\xi}_x ) + \xi ({\partial}_x \eta - {\eta}_x) - \eta ({\partial}_x \xi - {\xi}_x) = \xi{\partial}_x\eta-\eta{\partial}_x\xi \]
\[    ([{\xi}_1,{\eta}_1])_x = (\xi {\eta}_{xx} - \eta {\xi}_{xx}) + \xi ({\partial}_x {\eta}_x - {\eta}_{xx}) - \eta ({\partial}_x {\xi}_x - {\xi}_{xx}) = \xi {\partial}_x {\eta}_x - \eta {\partial}_x {\xi}_x    \]
\[  (\{ {\xi}_3, {\eta}_3\})_{xx} = \xi {\eta}_{xxx} + {\xi}_x {\eta}_{xx} - {\eta}_x {\xi}_{xx} - \eta {\xi}_{xxx}  \Rightarrow ([{\xi}_2,{\eta}_2])_{xx}={\xi}_x{\eta}_{xx}-{\eta}_x{\xi}_{xx}+\xi{\partial}_x{\eta}_{xx}-\eta{\partial}_x{\xi}_{xx}   \]
 \[    ([{\xi}_3,{\eta}_3])_{xxx}=2{\xi}_x{\eta}_{xxx}-2{\eta}_x{\xi}_{xxx}+\xi {\partial}_x{\eta}_{xxx}-\eta{\partial}_x{\xi}_{xxx}  = 0 \]
a result not evident at all even when $n = 1$ but avoiding the integration of the third order linear equation that may not be possible for any section $\omega$.  \\  \\

\noindent
{\bf C)  NONLINEAR SEQUENCES}\\

Contrary to what happens in the study of Lie pseudogroups and in particular in the study of the " {\it algebraic} " ones defined by systems of algebraic OD or PD equations as we saw, {\it nonlinear operators do not in general admit} CC. However and though the study of geometric objects is out of the scope of this paper, we only point out that the work of Vessiot has been proving that the situation is completely different for Lie pseudogroups and we just recall the case of the Riemann tensor and Bianchi identities [12, 13, 19]. On the contrary, we shall give details on the "{ \it nonlinear Spencer sequences} "  existing for lie pseudogroups [20] by proving that they are just describing the approach adopted by the brothers E. and F. Cosserat in 1909 [21, 22, 23]. In fact, if Spencer had been asking one of his students in 1970 to describe them when $n = 3$ for the group of rigid motions in space, {\it the student should have recovered one by one all the formulas} that can be found in the Cosserat book as we shall now explain. Up to our knowledge, the two brothers never provided the CC of the fields they were introducing in their book and that can be found in the only existing references [24, 25, 26] that must be compared to [27, 28]. We finally point out that neither Spencer nor his close friend E. Kolchin did really understand the work of Vessiot on Lie pseudogroups in 1903 both with his work on the {\it differental Galois theory} of 1904 [29].  \\

Now we notice that $T$ is a natural vector bundle of order $1$ and $J_q(T)$ is thus a natural vector bundle of order $q+1$. Looking at the way a vector field and its derivatives are transformed under any $f\in aut(X)$ while replacing $j_q(f)$ by $f_q$, we obtain:\\
\[  {\eta}^k(f(x))=f^k_r(x){\xi}^r(x) \Rightarrow {\eta}^k_u(f(x))f^u_i(x)=f^k_r(x){\xi}^r_i(x)+f^k_{ri}(x){\xi}^r(x)\]
and so on, a result leading to:\\

\noindent
{\bf Lemma 1.C.1}: $J_q(T)$ is {\it associated} with ${\Pi}_{q+1}={\Pi}_{q+1}(X,X)$ that is we can obtain a new section ${\eta}_q=f_{q+1}({\xi}_q)$ from any section ${\xi}_q \in J_q(T)$ and any section $f_{q+1}\in {\Pi}_{q+1}$ by the formal formula:\\
\[ d_{\mu}{\eta}^k\equiv {\eta}^k_rf^r_{\mu}+ ...=f^k_r{\xi}^r_{\mu}+  ...  +f^k_{\mu+1_r}{\xi}^r , \forall 0\leq {\mid}\mu {\mid}\leq q\]
Similarly $R_q\subset J_q(T)$ is associated with ${\cal{R}}_{q+1}\subset {\Pi}_{q+1}$.\\

\noindent
{\bf Proposition 1.C.2}: There is a locally exact {\it first nonlinear Spencer sequence}:    \\
\[ 0\longrightarrow aut(X) \stackrel{j_{q+1}}{\longrightarrow} {\Pi}_{q+1}  \stackrel{\bar{D}}{\longrightarrow}T^*\otimes J_q(T)\stackrel{{\bar{D}}'}{\longrightarrow} {\wedge}^2T^*\otimes J_{q-1}(T)  \]
and a {\it restricted first nonlinear Spencer sequence}:\\
\[ \fbox{  $  0\longrightarrow \Gamma \stackrel{j_{q+1}}{\longrightarrow} {\cal{R}}_{q+1} \stackrel{\bar{D}}{\longrightarrow} T^*\otimes R_q\stackrel{{\bar{D}}'}{\longrightarrow}{\wedge}^2T^*\otimes J_{q-1}(T)  $  }  \]
with $\bar{D}f_{q+1}\equiv f_{q+1}^{-1}\circ j_1(f_q)-id_{q+1}={\chi}_q \Rightarrow {\bar{D}}'{\chi}_q(\xi,\eta)\equiv d {\chi}_q(\xi,\eta)-\{{\chi}_q(\xi),{\chi}_q(\eta)\}=0 $. Moreover, setting ${\chi}_0=A-id\in T^*\otimes T$, this sequence is locally exact if $det(A)\neq 0$.\\

\noindent
{\it Proof}: There is a canonical inclusion ${\Pi}_{q+1}\subset J_1({\Pi}_q)$ defined by $y^k_{\mu,i}=y^k_{\mu+1_i}$ and the composition $f^{-1}_{q+1}\circ j_1(f_q)$ is a well defined section of $J_1({\Pi}_q)$ over the section $f^{-1}_q\circ f_q=id_q$ of ${\Pi}_q$ like $id_{q+1}$. The difference ${\chi}_q=f^{-1}_{q+1}\circ j_1(f_q)-id_{q+1}$ is thus a section of $T^*\otimes  J_q(T)$ over $id_q$ and we have already noticed that $ id^{-1}_q(V({\Pi}_q))=J_q(T)$. For $q=1$ we get with $x = g(y), g^k_l((x) f^l_i(x) = {\delta}^k_i$:  \\
\[ {\chi}^k_{,i}=g^k_l{\partial}_if^l-{\delta}^k_i=A^k_i-{\delta}^k_i,\hspace{5mm} {\chi}^k_{j,i}=g^k_l({\partial}_if^l_j-A^r_if^l_{rj})  \]
The following useful formula is allowing to determine ${\chi}_q$ inductively:  \\
 \[     \fbox{  $  f_{q+1} ({\chi}_q) = j_1(f_q) - f_{q+1} = d f_{q+1} \Leftrightarrow f^k_r{\chi}^r_{\mu,i} + ... + f^k_{\mu + 1_r} {\chi}^r_{,i} = {\partial}_i f^k_{\mu} - f^k_{\mu + 1_i}  $  }  \]
 We refer to ([K1], p 215, 216) for the inductive proof of the local exactness, providing the only formulas that will be used later on and can be checked directly by the reader: \\
\[ \fbox{  $  \begin{array}{c}
{\partial}_i{\chi}^k_{,j}-{\partial}_j{\chi}^k_{,i}-{\chi}^k_{i,j}+{\chi}^k_{j,i}-({\chi}^r_{,i}{\chi}^k_{r,j}-{\chi}^r_{,j}{\chi}^k_{r,i})=0    \\
{\partial}_i{\chi}^k_{l,j}-{\partial}_j{\chi}^k_{l,i}-{\chi}^k_{li,j}+{\chi}^k_{lj,i}-({\chi}^r_{,i}{\chi}^k_{lr,j}+{\chi}^r_{l,i}{\chi}^k_{r,j}-{\chi}^r_{l,j}{\chi}^k_{r,i}-{\chi}^r_{,j}{\chi}^k_{lr,i})=0  
\end{array}     $   }  \]
Of course, in this framework, the kernels are taken with respect to the zero section of the vector bundles involved. It must be noticed that {\it all the indices range from} $1$ {\it to} $n$ and that the condition $det(A)\neq 0$ amounts to $\Delta=det({\partial}_if^k)\neq 0$ because $det(f^k_i)\neq 0$ by assumption. \\
\hspace*{12cm}   $ \Box$  \\

\noindent
{\bf Remark 1.C.3}: Rewriting the previous local formulas with $A$ instead of ${\chi}_0$ we get:  \\
 \[ \fbox{  $  \begin{array}{c}
 {\partial}_iA^k_j-{\partial}_jA^k_i-A^r_i{\chi}^k_{r,j}+A^r_j{\chi}^k_{r,i}=0   \\
 {\partial}_i{\chi}^k_{l,j}-{\partial}_j{\chi}^k_{l,i}-{\chi}^r_{l,i}{\chi}^k_{r,j}+{\chi}^r_{l,j}{\chi}^k_{r,i}-A^r_i{\chi}^k_{lr,j}+A^r_j{\chi}^k_{lr,i}=0  
\end{array}    $  }  \] 
When $q=1, g_2=0$, we find back {\it exactly} all the formulas presented by E. and F. Cosserat in ([21], p 123) and obtain the $18$ first order CC that can be found in ([25] p 79+80 or [24], p 101). Also, in the case of a Riemann structure, {\it the last two terms disappear and the quadratic terms are left but there is no way to introduce the Riemann tensor in this framework}.  \\

\noindent
{\bf Corollary 1.C.4}: There is a {\it second nonlinear Spencer sequence} stabilized at order $q$:\\
\[ 0 \longrightarrow {aut(X)} \stackrel{j_q}{\longrightarrow} {\Pi}_q \stackrel{{\bar{D}}_1}{\longrightarrow} C_1(T) \stackrel{{\bar{D}}_2}{\longrightarrow} C_2(T)  \]
where ${\bar{D}}_1$ and ${\bar{D}}_2$ are involutive and a {\it  restricted second nonlinear Spencer sequence}:  \\
\[ \fbox{  $  0\longrightarrow \Gamma \stackrel{j_q}{\longrightarrow} {\cal{R}}_q \stackrel{{\bar{D}}_1}{\longrightarrow} C_1 \stackrel{{\bar{D}}_2}{\longrightarrow} C_2   $  }  \]
such that ${\bar{D}}_1$ and ${\bar{D}}_2$ are involutive whenever ${\cal{R}}_q$ is involutive.\\

\noindent
{\it Proof}: With ${\mid}\mu{\mid}=q$ we have ${\chi}^k_{\mu,i}=-g^k_lA^r_if^l_{\mu+1_r}+\, terms(order \leq q)$. Setting ${\chi}^k_{\mu,i}=A^r_i{\tau}^k_{\mu,r}$, we obtain ${\tau}^k_{\mu,r}= - g^k_lf^l_{\mu+1_r}+terms(order\leq q)$ and ${\bar{D}}:{\Pi}_{q+1}\rightarrow T^*\otimes J_q(T)$ restricts to ${\bar{D}}_1:{\Pi}_q\rightarrow C_1(T)$. \\
Finally, setting $ A^{-1}=B=id-{\tau}_0$, we obtain successively:\\
\[  {\partial}_i{\chi}^k_{\mu,j}-{\partial}_j{\chi}^k_{\mu,i}+terms({\chi}_q) -(A^r_i{\chi}^k_{\mu+1_r,j}-A^r_j{\chi}^k_{\mu+1_r,i})=0  \]
\[  B^i_rB^j_s({\partial}_i{\chi}^k_{\mu,j}-{\partial}_j{\chi}^k_{\mu,i})+terms ({\chi}_q)-({\tau}^k_{\mu+1_r,s}-{\tau}^k_{\mu+1_s,r})=0  \]
We obtain $d {\tau}_{q+1}+terms({\tau}_q)=0$ and the operator ${\bar{D}}':T^*\otimes J_q(T)\rightarrow {\wedge}^2T^*\otimes J_{q-1}(T)$ restricts to an operator ${\bar{D}}_2:C_1(T)\rightarrow C_2(T)$. \\
In the case of Lie groups of transformations, the symbol of the involutive system $R_q$ {\it must} be $g_q=0$ providing an isomorphism ${\cal{R}}_{q+1}\simeq {\cal{R}}_q\Rightarrow R_{q+1}\simeq R_q$ and we have therefore $C_r={\wedge}^rT^*\otimes R_q$ for $ r=1,...,n$ like in the linear Spencer sequence.   \\
\hspace*{12cm}  $ \Box $ \\

\noindent
{\bf Remark 1.C.5}: In the case of the action of a Lie group $G$ on $X$. If $q$ is large enough, there is an isomorphism $X\times G \rightarrow {\cal{R}}_q \subset {\Pi}_q: (x,a) \rightarrow j_q(f)(x,a)$ obtained by eliminating the parameters and $C_r ={\wedge}^rT^*\otimes R_q$. If $\{ {\theta}_{\tau}\}$ with $1\leq  \tau \leq dim(G)$ is a basis of infinitesimal generators of this action, there is a morphism of Lie algebroids over $X$, namely $X\times {\cal{G}} \rightarrow R_q: {\lambda}^{\tau}(x) \rightarrow {\lambda}^{\tau}(x)j_q({\theta}_{\tau})$ with ${\xi}^k_{\mu}(x) = {\lambda}^{\tau}(x) {\partial}_{\mu} {\theta}^k_{\tau}(x)$. We obtain thus the crucial formula:  \\
\[  \fbox{ $   {\partial}_i {\xi}^k_{\mu} - {\xi}^k_{\mu + 1_i} = {\partial}_i ({\lambda}^{\tau} {\partial}_{\mu} {\theta}^k_{\tau}) - ({\lambda}^{\tau} {\partial}_{\mu + 1_i} {\theta}^k_{\tau}) = 
       ({\partial}_i {\lambda}^{\tau} ) {\theta}^k_{\tau} $  }   \]
The linear Spencer sequence $R_q \stackrel{D_1}{\longrightarrow} T^*\otimes R_q \stackrel{D_2}{\longrightarrow} {\wedge}^2T^*\otimes R_q \stackrel{D_3}{\longrightarrow} ... $ is thus  locally isomoprphic to the tensor product by ${\cal{G}}$ of the Poincar\'{e} sequence ${\wedge}^0T^* \stackrel{d}{\longrightarrow} {\wedge}^1T^* \stackrel{d}{\longrightarrow}   {\wedge}^2T^* \stackrel{d}{\longrightarrow} ...$ for the exterior derivative which is locally exact, a result superseding the BGG formalism as we claimed. \\

\noindent
{\bf D) VARIATIONAL CALCULUS }   \\   

In order to vary the fields ${\chi}_q $ in any variational procedure, we have to vary the sections $f_{q+1}$ and not the points, for example if $y = f(x)$, we may decide to vary $f$ without moving $x$ by setting $\delta f^k = {\eta}^k(y), \delta f^k_i = {\eta}^k_u(y) y^u_i, \delta f^k_{ij} = {\eta}^k_{uv}(y) y^u_i y^v_j + {\eta}^k_u(y) y^u_{ij}$ and more generally $\delta f_q = \sharp ({\eta}_q)$. This major result has been first discovered by the brothers Cosserat in 1909 [21] and by H. Weyl in 1918 [30]. 
We prove that {\it the procedure only depends on the linear Spencer operators and their formal adjoints} [22].  \\
For this, if $f_{q+1},g_{q+1} \in {\Pi}_{q+1}$ can be composed, we may set $f'_{q+1}=g_{q+1}\circ f_{q+1}$ and get:     \\
\[   {\bar{D}}f'_{q+1} = f^{-1}_{q+1}\circ g^{-1}_{q+1}\circ j_1(g_q)\circ j_1(f_q)-id_{q+1} = f^{-1}_{q+1}\circ {\bar{D}}g_{q+1}\circ j_1(f_q)+{\bar{D}}f_{q+1}   \]
   
\noindent
{\bf Lemma 1.D.1}: Passing to the limit $t \rightarrow 0$ with ${\chi}_q=\bar{D}f_{q+1}$ and $g_{q+1}=id_{q+1}+ t {\eta}_{q+1}+ ... $, we get:  \\ 
\[   \fbox{  $       \delta {\chi}_q= f^{-1}_{q+1}\circ d {\eta}_{q+1}\circ j_1(f_q)    $  }     \]
which {\it highly depends on the parametrization} of ${\chi}_q$. \\

\noindent
{\bf Example 1.D.2}: With $n a_i = g^r_k f^k_{ri}$, we obtain for $q = 1$:  \\
\[ \delta {\chi}^r_{,i} = \delta A^r_i = g^r_k (\frac{\partial {\eta}^k}{\partial y^u} - {\eta}^k_u) {\partial}_i f^u  \,\, \Rightarrow  \,\,  \delta det(A) = det(A) (\frac{\partial {\eta}^k}{\partial y^k} - {\eta}^k_k)   \]
\[  \delta {\chi}^r_{j,i} = g^r_k f^v_j (\frac{\partial {\eta}^k_v}{\partial y^u} - {\eta}^k_{uv}) {\partial}_i f^u - f^k_{rj} \delta A^r_i  \Rightarrow
  \delta {\chi}^r_{r,i} = ((\frac{\partial {\eta}^s_s}{\partial y^k} - {\eta}^s_{sk}) - n g^r_l a_r (\frac{\partial {\eta}^l}{\partial y^k} - {\eta}^l_k)) {\partial}_i f^k    \]

Now, if we consider the {\it action} integral $W = \int w({\chi}_1) dx$ considered by the brothers Cosserat, we may introduce 
${\cal{X}}^i_k = \frac{\partial w}{\partial {\chi}^k_{,i}}, {\cal{X}}^{j,i}_k = \frac{\partial w}{\partial {\chi}^k_{j,i}}$ and convenient linear combinations ${\cal{Y}}$ in order to get:  \\
\[  \delta W = \int ({\cal{Y}}^u_k (\frac{\partial {\eta}^k}{\partial y^u} - {\eta}^k_u) + {\cal{Y}}^{v,u}_k (\frac{\partial {\eta}^k_v}{\partial y^u} - {\eta}^k_{uv})) d y   \]
with $d y = \Delta d x$ and we are left with an integration by parts amounting to look for the adjoint of the Spencer sequence.  \\
By chance, in the situation considered by the brothers Cosserat, the situation is much simpler. Using the Killing system for the Euclidean metric over the target and its first prolongation, 
we have now $ {\eta }_{kl} + {\eta}_{lk} = 0 $ while using the metric to lower the upper indices and ${\eta}^k_{uv} = 0$. Changing slightly the notations , we obtain therefore:  \\  
\[     \delta W = \int ({\cal{Y}}^{kl}( \frac{\partial {\eta}_l}{\partial y^k} - {\eta}_{kl}) + {\cal{Y}}^{kl,r} \frac{\partial {\eta}_{kl}}{\partial y^r} ) d y   \]
Keeping in mind that the first summation is done over all the indices $(k, l)$ while the second is only done over the indices $(k < l)$. Integrating by parts, we finally obtain $ad(D_1)$  \\
\[    \delta W = - \int ( \frac{\partial {\cal{Y}}^{kl}}{\partial y^l}{\eta}_k+  ( \frac{\partial {\cal{Y}}^{kl,r}}{\partial y^r} + {\cal{Y}}^{kl} - {\cal{Y}}^{lk} ) {\eta}_{k<l} ) d y  + ....      \]
which are {\it exactly} the stress and couple-stress equations found by the brothers Cosserat in 1909. They can be parametrized by $ad(D_2)$ with $dim(C_2) = n^2(n^2 - 1)/4$ stress functions and we just provide the result when $n = 2$ with $({\phi}^1, {\phi}^2, {\phi}^3) $ with more classical notations as in [23]:  \\
\[  \fbox{  $  {\sigma}^{11}={\partial}_2{\phi}^1, {\sigma}^{12}=-{\partial}_1{\phi}^1, {\sigma}^{21}={\partial}_2{\phi}^2, {\sigma}^{22}=-{\partial}_1{\phi}^2, {\mu}^{12,1}={\partial}_2{\phi}^3+{\phi}^1, {\mu}^{12,2}=-{\partial}_1{\phi}^3+{\phi}^2  $  }  \]
An infinitesimal direct source approach can be also adopted in order to describe directly the two linear Spencer sequences that will be exhibited in the fundamental diagram I provided in Example 2.4. For this we may introduce the Spencer operator $d: J_{q+1}(T) \rightarrow T^* \otimes J_q(T): {\xi}_{q+} \rightarrow j_1({\xi}_q) - {\xi}_{q+1}$ by the formulas allowing to describe $D_1$ and its CC $D_2$ successively:  \\
\[  \fbox{  $   d_ i {\xi}^k_{\mu} - {\xi}^k_{\mu +1_i} = X^k_{\mu,i}  \,\, \Rightarrow  \,\,  d_i X^k_{\mu + 1_j} - d_j X^k_{\mu + 1_i} + X^k_{\mu + 1_j, i} - X^k_{\mu + 1_i, j} = 0  $  }  \]
Multiplying by a test function density ${\cal{X}}^{\mu, i}_k \in {\wedge}^{n-1} T^* \otimes J_q (T)^*$ and summing, we obtain the summation ${\cal{X}}^{\mu, i}_k X^k_{\mu,i}$ that we just need to integrate by parts in order to find the formally surjective operator $ad(D_1)$ by restriction to $R_{q+1} \subset J_{q+1}(T)$.  \\
In the Cosserat case dealing with the Killing system for the Euclidean metric, the main problem is that $R_1\subset J_1(T)$ is formally integrable but {\it not} involutive because $g_2 = 0$ and we {\it must} start with the involutive system $R_2 \subset J_2(T)$. We obtain thus the summation and integration by parts up to sign, decomposed on the basis $({\xi}^k, {\xi}^k_i)$ by using new dumb indices, but now over the source:  \\
\[ \fbox{  $ {\cal{X}}^{,i}_k (d_i {\xi}^k - {\xi}^k_i) + {\cal{X}}^{j,i}_k (d_i {\xi}^k_j - 0)  \,\,  \Rightarrow  \,\,  (d_r {\cal{X}}^{,r}_k) {\xi}^k + ( d_r {\cal{X}}^{i,r}_k  + {\cal{X}}^i_k ) {\xi}^k_i  + ...  $ } \]
This use of adjoint operators is missing in both the Cosserat {\it and} the BGG formalism as it is the {\it only} possibility to recover first order equations from the first order system $R_2 \subset J_1 (R_1)$.  \\  \\

\noindent
{\bf 2) DIFFERENTIAL MODULES}: (MACAULAY versus SPENCER)  \\

Contrary to the previous section, we now explain why the definition of the Spencer operator can also be presented in a totally independent way from a purely module theoretical point of view as a general tool allowing to understand the so-called " {\it inverse systems} " introduced by by F. S. Macaulay in 1916 [31].   \\

Let $A$ be a differential integral domain with $n$ derivations $({\partial}_1, ... {\partial}_n) $ and differential field of quotients $K = Q(A)$ with standard derivation ${\partial}_i (a / b) = (b {\partial}_i a  - a {\partial}_i b) / b^2, \forall a, b \in A, b \neq 0$. If $y=(y^1, ... ,y^m)$ are differential indeterminates, then $D = A[d_1, ..., d_n] = A[d]$ acts on $y^k$ by setting $d_i y^k=y^k_i \longrightarrow d_{\mu}y^k=y^k_{\mu}$ with $d_iy^k_{\mu}=y^k_{\mu+1_i}$, $y^k_0=y^k$ and $d_i\mid_A= {\partial}_i$. We may thus use the jet coordinates in a formal way. Therefore, if a system of OD/PD equations is written in the form ${\Phi}^{\tau}\equiv a^{\tau\mu}_ky^k_{\mu}=0$ with coefficients $a \in K$, we may introduce the free differential module $Dy=Dy^1+ ... +Dy^m\simeq D^m$ and consider the differential {\it module of equations} $
I = D \Phi \subset D y$ both with the residual {\it differential module} $M = D y / D \Phi$ or $D$-module and we may set $M = { }_D M$ if we want to specify the ring of differential operators. We may introduce the formal {\it prolongation} with respect to $d_i$ by setting $d_i{\Phi}^{\tau}\equiv a^{\tau\mu}_ky^k_{\mu+1_i}+({\partial}_ia^{\tau\mu}_k)y^k_{\mu}$ in order to induce maps $d_i:M \longrightarrow M:{\bar{y} }^k_{\mu} \longrightarrow {\bar{y}}^k_{\mu+1_i}$ by residue with respect to $I$ if we use to denote the residue $Dy \longrightarrow M: y^k \longrightarrow {\bar{y}}^k$ by a bar like in algebraic geometry. However, for simplicity, we shall not write down the bar when the background will indicate clearly if we are in $Dy$ or in $M$. As a byproduct, the differential modules we shall consider will always be {\it finitely generated} ($k=1,...,m<\infty$) and {\it finitely presented} ($\tau=1, ... ,p<\infty$). Equivalently, introducing the {\it matrix of operators} ${\cal{D}}=(a^{\tau\mu}_kd_{\mu})$ with $m$ columns and $p$ rows, we may introduce the morphism $D^p \stackrel{{\cal{D}}}{\longrightarrow} D^m:(P_{\tau}) \longrightarrow (P_{\tau}{\Phi}^{\tau})$ over $D$ by acting with $D$ {\it on the left of these row vectors} while acting with ${\cal{D}}$ {\it on the right of these row vectors} by composition of operators with $im({\cal{D}})=I$. The {\it presentation} of $M$ is defined by the exact cokernel sequence $D^p \stackrel{{\cal{D}}}{\longrightarrow} D^m \longrightarrow M \longrightarrow 0 $. We notice that the presentation only depends on $K, D$ and $\Phi$ or $ \cal{D}$, that is to say never refers to the concept of (explicit local or formal) solutions. It follows from its definition that $M$ can be endowed with a {\it quotient filtration} obtained from that of $D^m$ which is defined by the order of the jet coordinates $y_q$ in $D_qy$. We have therefore the {\it inductive limit} $0 \subseteq M_0 \subseteq M_1 \subseteq ... \subseteq M_q \subseteq ... \subseteq M_{\infty}=M$ with $d_iM_q\subseteq M_{q+1}$ and $M=DM_q$ for $q\gg 0$ with prolongations $D_rM_q\subseteq M_{q+r}, \forall q,r\geq 0$. As we shall see, it is important to notice that it may be sometimes quite difficult to work out $I_q$ or $M_q$ from a given presentation which is not involutive .   \\ 

\noindent
{\bf Definition 2.1}: An exact sequence of morphisms finishing at $M$ is said to be a {\it differential resolution} of $M$ and is the module counter-part of a differential sequence. If the differential modules involved apart from $M$ are free, that is isomorphic to a certain power of $D$, we shall say that we have a {\it free resolution} of $M$.  \\

Having in mind that $A$ is a left $D$-module with the action $(D,A) \longrightarrow A:(d_i,a)\longrightarrow {\partial}_ia$ and that $D$ is a bimodule over itself with $PQ\neq QP$, {\it we have only two possible constructions}:  \\

\noindent
{\bf Definition 2.2}: We may define the right differential module ${hom}_D(M, D)$ with:  \\
 \[   (f P)(m) = (f(m))P \Rightarrow  (f P Q)(m) = ((f P)(m) Q = ((f(m))) P) Q = ((f(m)) P Q    \]

\noindent
{\bf Definition 2.3}: We may define the {\it system} $R=hom_A (M,A)$ and set $R_q=hom_A (M_q,A)$ as the {\it system of order} $q$. We have the {\it projective limit} $R=R_{\infty} \longrightarrow ... \longrightarrow R_q \longrightarrow ... \longrightarrow R_1 \longrightarrow R_0$. It follows that $f_q\in R_q:y^k_{\mu} \longrightarrow f^k_{\mu}\in K$ with $a^{\tau\mu}_kf^k_{\mu}=0$ defines a {\it section at order} $q$ and we may set $f_{\infty} = f \in R$ for a section of $R$. For an arbitrary differential ring $A$ or differential field $K$, {\it such a definition has nothing to do with the concept of a formal power series solution}.  \\

\noindent
{\bf Proposition 2.4}: ({\it Macaulay's secret}) When $M$ is a left $D$-module, then $R$ is also a left $D$-module. \\
 
\noindent
{\it Proof}: As $D$ is generated by $A$ and $T$ as we already said, let us define:  \\
\[  \fbox{  $  \begin{array}{c}
(af)(m)=af(m)= f(am), \hspace{4mm} \forall a \in A, \forall m \in M \\
(\xi f)(m)=\xi (f(m)) - f(\xi m), \hspace{4mm} \forall \xi=a^id_i\in T,\forall m\in M  
\end{array}   $   }  \]
In the operator sense, it is easy to check that $d_ia=ad_i+{\partial}_ia$ and that $\xi\eta - \eta\xi=[\xi,\eta]$ is the standard bracket of vector fields. We finally get $(d_if)^k_{\mu}=(d_if)(y^k_{\mu})={\partial}_if^k_{\mu}-f^k_{\mu +1_i}$ and recover {\it exactly} the Spencer operator of the previous section though {\it this is not evident at all}. We obtain thus a well defined operator $R\longrightarrow T^*\otimes R:f \longrightarrow dx^i\otimes d_if$ first introduced, up to sign, by F.S. Macaulay as early as in $1916$ for systems with constant coefficients [31]. A {\it modular equation} of order $q$ is just a way to write down a section $f_q \in R_q$ by using an implicit summation with coefficients in $A$. If a defining equation is $\Phi \equiv a^{\mu}_k f^k_{\mu}= 0$ for $f_q$, then $f_{q+1} \in R_{q+1}$ is satisfying $d_i \Phi \equiv  a^{\mu}_k f^k_{\mu + 1_i} + ({\partial}_i a^{\mu}_k) f^k_{\mu} = 0$ by first prolongation but {\it also} $a^{\mu}_k ({\partial}_i f^k_{\mu}) + ({\partial}_i a^{\mu}_k) f^k_{\mu} = 0$ and thus $a^{\mu}_k ({\partial}_i f^k_{\mu} - f^k_{\mu + 1_i}) = 0$ by subtraction as a way to recover at once the Spencer operator.  \\
\hspace*{12cm}  $\Box $  \\

\noindent
{\bf Example 2.5}: With $m = n = 1$ and $K = \mathbb{Q}$, we may consider the second order equation $y_{xx} - y = 0$ with prolongations $y_{xxx} - y_x =0, y_{xxxx} - y = 0$  and so on. We have only two parametric jets, namely $(y, y_x)$ and we may choose $(1, 0)$ to obtain a section $f' = (1, 0, 1, 0, ...)$ or $(0, 1)$ to obtain a section $f" = (0, 1, 0, 1, 0, ...)$. We obtain therefore $d_x f' = (0, -1, 0, ...) = - f"$ and $d_x f" = (- 1, 0, -1, ...) = - f'$ with a negative sign with respect to Macaulay. The general solution is a linear combination of $ch(x)$ and $ sh(x)$ with constant coefficients and a single generator, for example $ch(x) = \frac{1}{2}(e^x + e^{-x}) = 1 + \frac{1}{2} x^2 + \frac{1}{24} x^4 + ...  \Rightarrow  sh(x) = \frac{1}{2}(e^x - e^{-x}) = 
x + \frac{1}{6} x^3 + ...$, a result proving that a section $f_q$ may not provide a solution unless $f_q = j_q(f)$ [32, 33]. \\

\noindent
{\bf Definition 2.6}: A differential module $F$ is said to be {\it free} if $F \simeq D^r$ for some integer 
$r > 0$ and we shall {\it define} $rk_D(F) = r$. If $F$ is the biggest free differential module contained in $M$, then $M/F$ is a torsion differential module with $hom_D(M/F,D)=0$ and we shall {\it define} the {\it differential rank} of $M$ to be $rk_D(M)=rk_D(F)=r$. \\

\noindent
{\bf Proposition 2.7}: If $0 \rightarrow M' \rightarrow M \rightarrow M" \rightarrow 0$ is a short exact sequence of differential modules and maps or operators, we have $
rk_D(M)=rk_D(M') + rk_D(M")$. \\

\noindent
{\bf Corollary 2.8}:({\it Euler-Poincar\'{e} characteristic}) In a formally exact free resolution of $M$, the alternate sum of dimensions is equal to $rk_D(M) = m - \beta$.   \\

\noindent
{\bf 3) MOTIVATING EXAMPLES}  \\

Each of the following examples is illustrating at least one of the differential double duality problems involved in possible applications. \\

\noindent
{\bf Example 3.1}: ({\it Macaulay I}) With $n = 3, m = 1$, one of the simplest but most instructive examples has been provided by Macaulay in 1916 [31]. Let us consider the second order system ${\eta}^1 \equiv d_{11} y = 0, {\eta}^2 \equiv d_{13} y - d_2 y = 0$. With a few crossed derivatives, one can find easily the only generating second order CC  $\zeta \equiv 
{\eta}^1_{13} - {\eta}^2_{11} - {\eta}^1_2 = 0$ and obtain the formally exact sequence that will be shown to be neither a Janet nor a Spencer sequence, namely:  \\
\[   \fbox{  $   0 \longrightarrow  \Theta  \longrightarrow  1  \underset 2{\stackrel{{\cal{D}}}{\longrightarrow}}  2  \underset 2{\stackrel{{\cal{D}}_1}{\longrightarrow}}  1  \longrightarrow  0  $ } \]
with Euler-Poincar\'{e} characteristic $ rk_D(M) = 1 - 2 + 1 = 0$. In fact, introducing the two operators $P = d_{11}, Q = d_{13} - d_2 \in D = \mathbb{Q} [d_1, d_2, d_3] = \mathbb{Q}[d]$ while taking into account that they have constant coefficients, we have the only CC $P  Q = Q P \Rightarrow  Q {\eta}^1 - P {\eta}^2 = 0$. We have the adjoint sequence:  \\
\[ \fbox{ $  0  \longleftarrow  1  \underset 2{\stackrel{ ad({\cal{D}})}{\longleftarrow} } 2  \underset 2{ \stackrel{ad({\cal{D}}_1)}{\longleftarrow}} 1  \longleftarrow  \Upsilon \longleftarrow 0  $ } \]

However the problem is that this system is neither formally integrable though its symbol is seen to be involutive by changing linearly the coordinates through a permutation $ (1, 2, 3) \rightarrow (3, 1, 2)$ providing one equation of class $3$ and one equation of class $2$ in the corresponding Janet tabular. Indeed, one prolongation is adding $d_{12} y = 0 $ while another prolongation is adding $ d_{22} y = 0$ and we should start with a new second order system $R_2 \subset J_2(E)$ defined by four equations and Janet tabular obtained as follows after doing the permutation $(1, 2, 3) \rightarrow (3, 2, 1)$:  \\
\[    \left\{  \begin{array}{lcc}
d_{33} y & = & 0  \\
d_{23} y & = & 0  \\
d_{22} y & = & 0  \\
d_{13} y - d_2 y & =  & 0
\end{array} \right.
\fbox{  $  \begin{array}{ccc}
1 & 2 & 3 \\
1 & 2 & \bullet  \\
1 & 2 & \bullet  \\
1 & \bullet & \bullet  
\end{array}  $  }  \]
 We obtain $dim(g_2) = dim(g_3) = dim(g_4) = ... = 2$ with parametric jets $(y_{11}, y_{12}), (y_{111}, y_{112}), ... $ and so on. We obtain for example the long exact $\delta$-sequence:  \\
\[  0 \rightarrow  g_5  \stackrel{\delta}{\rightarrow} T^* \otimes  g_4 \stackrel{\delta}{\rightarrow} {\wedge}^2 T^* \otimes  g_3 \stackrel{\delta}{\rightarrow} {\wedge}^3 T^* \otimes  g_2 \rightarrow  0   \]
 
In actual practice, the only difficulty of this example has been to find specific coordinates called $\delta$-{\it regular} that allow to check both the involutivity of the symbol and the formal integrability of the system that are absolutely needed in order to construct the corresponding Janet sequence [12]. It remains to construct the corresponding Spencer sequence by using the {\it fundamental diagram I} as follows from the Janet sequence for the trivially involutive operator $j_2$ with $dim(E) = 1$[13]: \\
 \[  \fbox{  $    \begin{array}{rcccccccccccccl}
 &&&&&& 0 & & 0 & & 0 & & 0 & & \\
 &&&&&& \downarrow & & \downarrow & & \downarrow &  & \downarrow & & \\
  && 0 & \longrightarrow  & \Theta &\stackrel{j_2}{\longrightarrow}& 6 &\stackrel{D_1}{\longrightarrow}& 16 &\stackrel{D_2}{\longrightarrow} & 14 &  \stackrel{D_3}{\longrightarrow} & 4 &\longrightarrow &  0 \\
 & &&&&& \downarrow & & \downarrow & &  \downarrow &  & \parallel &  &   \\
  & & 0 & \longrightarrow & 1 & \stackrel{j_2}{\longrightarrow} & 10 & \stackrel{D_1}{\longrightarrow} & 20 &\stackrel{D_2}{\longrightarrow} & 15 &  \stackrel{D_3}{\longrightarrow} & 4 &   \longrightarrow & 0 \\
  & & & & \parallel & & \downarrow  & & \downarrow  &  & \downarrow &   & \downarrow &     &  \\
   0 & \longrightarrow & \Theta &\longrightarrow & 1 & \stackrel{{\cal{D}}}{\longrightarrow} & 4 & \stackrel{{\cal{D}}_1}{\longrightarrow} & 4 &  \stackrel{{\cal{D}}_2}{\longrightarrow} & 1 & \longrightarrow & 0  &  &  \\
   &&&&&& \downarrow & & \downarrow & & \downarrow &  &   &  &  \\
   &&&&&& 0 && 0 & & 0 & &  &  &
   \end{array}  $  }    \]
 We have framed the two next diagrams because similar diagrams can be used for most of the following examples. The first one is commutative and exact while depending on prolongations of the four given PD equations:  \\  \\
 
 \[ \fbox{  $  \begin{array}{ccccccccccc}
 && 0 && 0 & & 0 & & 0 & &   \\
 && \downarrow  && \downarrow  & & \downarrow  & &\downarrow  & &   \\
  0& \rightarrow& g_3 &  \longrightarrow & S_3 T^* \otimes E  & \longrightarrow  & T^* \otimes  F_0 &  \longrightarrow  & F_1  &  \longrightarrow & 0  \\
  &&\downarrow && \downarrow & & \downarrow & \searrow &  \parallel &  &    \\
   0 & \rightarrow & R_3 & \longrightarrow  & J_3(E) & \longrightarrow  & J_1(F_0) &  \longrightarrow & F_1 &  \longrightarrow  & 0  \\
   & & \downarrow& & \downarrow  & & \downarrow  &  & \downarrow &   &   \\
    0  & \rightarrow & R_2 & \longrightarrow & J_2(E) & \longrightarrow & F_0 & \rightarrow & 0 &  &   \\
   && \downarrow  && \downarrow & & \downarrow & &  &  &   \\
   && 0  && 0 && 0 & &  & &
   \end{array}  $  }   \]

 \[ \fbox{  $  \begin{array}{ccccccccccc}
 && 0 && 0 & & 0 & & 0 & &   \\
 && \downarrow  && \downarrow  & & \downarrow  & &\downarrow  & &   \\
  0& \rightarrow& 2 &  \longrightarrow & 10 & \longrightarrow  & 12&  \longrightarrow  & 4 &  \longrightarrow & 0  \\
  &&\downarrow && \downarrow & & \downarrow & \searrow &  \parallel &  &    \\
   0 & \rightarrow & 8 & \longrightarrow  & 20& \longrightarrow  &  16&  \longrightarrow & 4 &  \longrightarrow  & 0  \\
   & & \downarrow  & & \downarrow  & & \downarrow  &  & \downarrow &   &   \\
    0  & \rightarrow & 6 & \longrightarrow & 10 & \longrightarrow & 4 & \rightarrow & 0 &  &   \\
   && \downarrow  && \downarrow & & \downarrow & &  &  &   \\
   && 0  && 0 && 0 & &  & &
   \end{array}  $  }   \]   

 The second one is commutative with exact lines and only depends on algebraic computations on the various symbol maps:  \\

 \[ \fbox{  $  \begin{array}{ccccccccccc}
 && 0 && 0 & & 0 & & & &   \\
  && \downarrow  && \downarrow  & & \downarrow  & & & &   \\
  0 & \longrightarrow  & g_3 & \longrightarrow & S_3T^* \otimes E  & \longrightarrow & T^* \otimes F_0 &  \longrightarrow  & F_1   &  \longrightarrow  & 0  \\
  && \hspace{3mm} \downarrow \delta && \hspace{3mm}  \downarrow \delta  & & \parallel & &  &  &    \\
   0 & \longrightarrow & T^* \otimes g_2  & \longrightarrow  & T^* \otimes S_2T^* \otimes E&  \longrightarrow  & T^* \otimes F_0  & \longrightarrow &  0  &   &   \\
   & & \hspace{3mm}  \downarrow \delta & & \hspace{3mm} \downarrow \delta  & & \downarrow  &  &  &   &   \\
   0 & \longrightarrow & \fbox{ $ {\wedge}^2 T^* \otimes  T^* \otimes E $ }  & = & {\wedge}^2 T^* \otimes T^* \otimes E  & \longrightarrow  &    0  & & & &    \\
   & & \hspace{3mm} \downarrow \delta  & \searrow  & \hspace{3mm} \downarrow \delta & & & &  &  &   \\
    0  & \longrightarrow  & {\wedge}^3 T^* \otimes E  & =  & {\wedge}^3 T^* \otimes E & \longrightarrow  & 0  &  &  &   \\
     & & \downarrow & & \downarrow  & & & & & &  \\
   & & 0 & & 0 & & & & & &
   \end{array}  $  }   \]   
 
 \[ \fbox{  $  \begin{array}{ccccccccccc}
 && 0 && 0 & & 0 & & & &   \\
  && \downarrow  && \downarrow  & & \downarrow  & & & &   \\
  0 & \longrightarrow  & 2 & \longrightarrow & 10 & \longrightarrow & 12 &  \longrightarrow  & 4   &  \longrightarrow  & 0  \\
  && \hspace{3mm} \downarrow \delta && \hspace{3mm}  \downarrow \delta  & & \parallel & &  &  &    \\
   0 & \longrightarrow & 6 & \longrightarrow  &  18 &  \longrightarrow  & 12 & \longrightarrow &  0  &   &   \\
   & & \hspace{3mm}  \downarrow \delta & & \hspace{3mm} \downarrow \delta  & & \downarrow  &  &  &   &   \\
   0 & \longrightarrow & \fbox{ $ 9 $ } & = & 9 & \longrightarrow  &    0  & & & &    \\
   & & \hspace{3mm} \downarrow \delta  & \searrow  & \hspace{3mm} \downarrow \delta & & & &  &  &   \\
    0  & \longrightarrow  & 1 & = & 1 & \longrightarrow  & 0  &  &  &   \\
     & & \downarrow & & \downarrow  & & & & & &  \\
   & & 0 & & 0 & & & & & &
   \end{array}  $  }   \]   
Chasing in the diagram, we discover that $dim(F_1) = 4$ is the cohomology at $\fbox{ $ {\wedge}^2 T^* \otimes E $ } = \fbox{9} $ of the first vertical $\delta$-sequence on the left which is induced by the second {\it exact} vertical $\delta$-sequence and is equal indeed to $ 2 - 6 + 9 - 1 = 4 $. In a more direct way, one has $dim (B_2) = 6 - 2 = 4 $ for defining coboundary elements and $dim (Z_2) = 9 - 1 = 8$ for defining cocycle elements, that is to say $dim (H_2) = dim (Z_2/B_2) = 8 - 4 = 4$ This striking result is only depending on $g_2$, even if the given system is not homogeneous because it contains the PD equation $d_{13} y - d_2 y = 0$. Such a result will be coherent with the fact that the Riemann bundle will only depend on the cohomology of a $\delta$-sequence depending on the first order symbol of the Killing operator in Riemann geometry with a similar result for the Weyl bundle in conformal Riemannian geometry. In fat, we have pointed out in many books and papers that the Vessiot structure equations of 1903 have never been acknowledged by E. Cartan and successors during more than one century, the only known example being that of constant Riemannian geometry with only one Vessiot structure constants (See [19] for more details). \\
 Finally, pushing one step further on, similar diagrams can be obtained and we have the $\delta$-sequence:  \\
 \[         0  \rightarrow g_4 \stackrel{\delta}{\rightarrow}  T^* \otimes  g_3   \stackrel{\delta}{\rightarrow}  \fbox{  $ {\wedge}^2 T^* \otimes  g_2  $  }  \stackrel{\delta }{\rightarrow} 
              {\wedge}^3 T^* \otimes  T^* \otimes E  \rightarrow  0   \]
As $dim (E) = 1$, we obtain now $dim (B_2) = 6 - 2 = 4$ and $ dim ( Z_2) = 6 - 3 = 3$, leading to $dim (F_1) = 4 - 3 = 1$ in a coherent way.  \\

\noindent
{\bf Example 3.2}: ({\it Bose conjecture}) This conjecture is too much involved to be discussed in this paper but it can be illustrated by an example which is one of the rare ones exhibiting a mixture of second and third order CC [15]. It is also allowing to present the solution of certain problems concerning involution which is crucial for exhibiting differential sequences in the framework of differential geometry while comparing them to differential resolutions in the framework of differential homological algebra. This example is also one of the best showing the importance of involutive resolutions, namely finite length differential sequences in which {\it all} the operators are involutive (formally integrable with involutive symbols), compared to other resolutions. With $ m = n = 3$, trivial differential field $K = \mathbb{Q}$ and ring $D = K [d_1, d_2, d_3] = K[d]$ of differential operators, let us consider the $D$-module $M$ defined by the second order operator ${\cal{D}} : \xi \rightarrow \eta$ or system $R_2 \subset J_2(E)$ projecting onto $J_1(E)$: \\
\[    ({\xi}^1, {\xi}^2, {\xi}^3) \rightarrow (d_{33}{\xi}^3 - d_1{\xi}^1 = {\eta}^1, d_{23}{\xi}^3 - d_1{\xi}^2 - {\xi}^3 =  {\eta}^2)  \]
A first important question is to look for a convenient CC operator ${\cal{D}}_1: \eta \rightarrow \zeta$ in order to start the construction of a differential sequence that can be either a Janet sequence or a Spencer sequence if we want to obtain formally exact differential sequences. As we shall discover, such an example is very far from the Poincar\'{e} sequence for the exterior derivative, though it has constant coefficients. \\                                                                                                                                                                                                                                                                                                                                                                                                                                                                                                                                                                                                                                                                                                                                                                                                                                                                                                                                                                                                                                                                                                                                                                                                                                                                                                                                                                                                                                                                                                                                                                                                                                                                                                                                                                                                                                                                                                                                                                                                                                                                                                                                                                                                  

A first point, {\it never} considered through all the discretizing papers quoted in the references, is concerning {\it involutivity}. Of course, a modern intrinsic definition is through the exactness of {\bf all} the Spencer $\delta$-sequences, .... an inifinite number in the present situation. In actual practice, things are much more delicate because the effective test discovered by Janet in 1920 through the use of the so-called {\it Janet tabular} highly depends on the coordinate system as we shall now discover:   \\
\[  \left\{ \begin{array}{lcc}
d_{33}{\xi}^3- d_1{\xi}^1     & = & 0 \\
d_{23}{\xi}^3 - d_1{\xi}^2 - {\xi}^3     &   =  &  0  \\
d_{13}{\xi}^2 - d_{12} {\xi}^1 + d_3 {\xi}^3 & =  &  0  
\end{array} \right.
\fbox{ $  \begin{array}{ccc}
1 & 2 & 3  \\
1 & 2 & \bullet \\
1 & \times & \bullet
\end{array} $ } \]  
In fact, changing linearly the coordinates, we may easily make $d_{33}{\xi}^2$ appearing, for example by setting ${\bar{x}}^1 = x^1, {\bar{x}}^2 = x^2, {\bar{x}}^3 = x^1 + x^3$ and suppressing the "bar" for simplicity, we obtain the new Janet tabular with specific notations:  \\
\[  \left\{ \begin{array}{lcc}
d_{33}{\xi}^3 - d_1{\xi}^1 - d_ 3 {\xi}^1    & = & {\eta}^1 \\
d_{33}{\xi}^2 + d_{13} {\xi}^2 - d_{12} {\xi}^1 - d_{23}{\xi}^1+ d_3{\xi}^3     &   =  &  {\eta}^2  \\
d_{23}{\xi}^3 - d_1 {\xi}^2 - d_3 {\xi}^2 - {\xi}^3 & =  & {\eta }^3
\end{array} \right.
\fbox{ $  \begin{array}{ccc}
1 & 2 & 3  \\
1 & 2 &  3  \\
1 & 2 & \bullet
\end{array} $ } \]  
We obtain therefore $d_3 {\eta}^3 - d_2 {\eta}^1 + {\eta}^2 = 0$, a result showing that the new coordinates are $\delta$-regular. The system $R^{(1)}_2 \subset J_2(E)$ is thus involutive ( {\it formally integrable with an involutive symbol}) and ${\cal{D}}$ has a single CC in the following commutative and exact {\it Fundamental Diagram I} which is linking the Janet and Spencer sequences:  \\
 
 \[ \fbox{  $  \begin{array}{rcccccccccccccl}
 &&&&&& 0 & & 0 & &0 & & 0 &  \\
 &&&&&& \downarrow && \downarrow && \downarrow &  & \downarrow &  \\
  && 0& \rightarrow& \Theta &\stackrel{j_2}{\longrightarrow}&C_0 &\stackrel{D_1}{\longrightarrow}& C_1 &\stackrel{D_2}{\longrightarrow} & C_2 &  \stackrel{D_3}{\longrightarrow}& C_3 &\rightarrow &  0 \\
 & &&&&& \downarrow & & \downarrow & &  \downarrow &  & \downarrow &     \\
  & & 0 & \rightarrow & E & \stackrel{j_2}{\longrightarrow} & C_0(E) & \stackrel{D_1}{\longrightarrow} & C_1(E) &\stackrel{D_2}{\longrightarrow} & C_2 &  \stackrel{D_3}{\longrightarrow} & C_3(E) &   \rightarrow & 0 \\
  & & & & \parallel && \hspace{5mm}\downarrow {\Phi}_0 & &\hspace{5mm} \downarrow {\Phi}_1 &  & \hspace{5mm} \downarrow {\Phi}_2 &    &   \hspace{5mm}\downarrow {\Phi}_3 & \\
   0 & \rightarrow & \Theta &\rightarrow & E & \stackrel{\cal{D}}{\longrightarrow} & F_0 & \stackrel{{\cal{D}}_1}{\longrightarrow} & F_1 & \stackrel{{\cal{D}}_2}{\longrightarrow} & F_2 & \stackrel{{\cal{D}}_3}{\longrightarrow} & F_3 & \rightarrow  &  0 \\
   &&&&&& \downarrow & & \downarrow & & \downarrow &  &  \downarrow &   \\
   &&&&&& 0 && 0 & & 0 & &  0 &  
   \end{array}  $  }   \]

 \[ \fbox{  $  \begin{array}{rcccccccccccccl}
 &&&&&& 0 & & 0 & &0 & & 0 &  \\
 &&&&&& \downarrow && \downarrow && \downarrow &  & \downarrow &  \\
  && 0& \rightarrow& \Theta &\stackrel{j_2}{\longrightarrow}& 27 &\stackrel{D_1}{\longrightarrow}& 59 &\stackrel{D_2}{\longrightarrow} & 45 &  \stackrel{D_3}{\longrightarrow}& 12 &\rightarrow &  0 \\
 & &&&&& \downarrow & & \downarrow & &  \parallel &  & \parallel &     \\
  & & 0 & \rightarrow & 3 & \stackrel{j_2}{\longrightarrow} & 30 & \stackrel{D_1}{\longrightarrow} & 60 &\stackrel{D_2}{\longrightarrow} & 45 &  \stackrel{D_3}{\longrightarrow} & 12 &   \rightarrow & 0 \\
  & & & & \parallel & & \downarrow  & & \downarrow  &  & \downarrow &   & \downarrow &     &   \\
   0 & \rightarrow & \Theta &\rightarrow & 3 & \stackrel{\cal{D}}{\longrightarrow} & 3 & \stackrel{{\cal{D}}_1}{\longrightarrow} & 1 &  \longrightarrow & 0 &  & 0  &  &   \\
   &&&&&& \downarrow & & \downarrow & &  &  &   &   \\
   &&&&&& 0 && 0 & & & &  &  
   \end{array}  $  }   \] 

It is essential to point out that the central exact hybrid sequence is at the same time a Janet sequence for the trivially involutive operator $j_2$ and a Spencer sequence for the first order system $J_3(E)  \subset J_1(J_2(E))$ over $J_2(E)$. For example, when $n = 2, m = 1$, we have the Janet tabular:    \\
\[  \left\{   \begin{array}{rcc}
d_{22} y & = &  0  \\
d_{12} y & = & 0   \\
d_{11} y & = & 0  \\
d_2 y & = & 0  \\
d_1 y & = &  0  \\
   y  &  =  &  0  
   \end{array} \right.
\fbox{  $  \begin{array}{cc}
1 & 2 \\
1&  \bullet  \\
1 & \bullet  \\
\bullet & \bullet  \\
\bullet & \bullet  \\
\bullet & \bullet  
\end{array}  $  } 
\hspace{1cm} \Rightarrow  \hspace{1cm}  0 \longrightarrow 1 \stackrel{j_2}{\longrightarrow} 6 \stackrel{D_1}{\longrightarrow} 8 \stackrel{D_2}{\longrightarrow} 3  \longrightarrow 0  \]

Accordingly and contrary to what is claimed in the mechanical literature today, there is no conceptual difference between the Janet and the Spencer sequences from a purely homological point of view, even if the dimensions of the vector bundles involved may be quite different. In fact, this is just like saying that the integration of the second order OD equation $d_{xx} \xi = 0$ is absolutely equivalent to the integration of the first order system $d_x y - y_x =0, d_x y_x = 0$. In particular, the use of the exterior derivative seems to have absolutely no meanin in this framework and we shall explain in the next section why things may be quite different for certain mechanical equations because of the Lie group theoretical background involved. \\  \\

A second question is to determine its torsion submodule $t(M)$ or, equivalently, to know whether ${\cal{D}}$ can be parametrized by a certain operator ${\cal{D}}_{-1}$ through a certain number of arbitrary potential functions $\phi$. Using differential double duality, we may construct the adjoint  operator $ad({\cal{D}})$ by multiplying these equations respectively by $
({\mu}^1, {\mu}^2)$, adding and integrating by parts in order to get successively:  \\
\[  ad({\cal{D}}): ({\mu}^1, {\mu}^2) \rightarrow (d_1 {\mu}^1 = {\nu}^1, d_1 {\mu}^2 = {\nu}^2, d_{33}{\mu}^1 + d_{23} {\mu}^2 - {\mu}^2 = {\nu}^3 ) \]
\[  ad({\cal{D}}_{-1}): ({\nu}^1, {\nu}^2, {\nu}^3) \rightarrow d_{33} {\nu}^1 + d_{23} {\nu}^2 - d_1 {\nu}^3  - {\nu}^2 = \theta \]
\[ \fbox{  $   {\cal{D}}_{-1}: \phi \rightarrow (d_{33} \phi = {\eta}^1, d_{23} \phi - \phi = {\xi}^2, d_1 \phi = {\xi}^3) $  }   \]
There is a new second order CC for ${\cal{D}}{-1}$, namely ${\eta}^3 \equiv  d_{33} {\xi}^2 - d_{23}{\xi}^1 +  {\xi}^1 = 0$ and we check at once that $ d_1 {\eta}^3 = 0$, that is $t(M) $ is generated by ${\eta}^3$ because we have:  \\
   \[  (d_{23} - 1){\eta}^1 -  d_{33} {\eta}^2  = ({\xi}^2_{133} + {\xi}^3_{33}  - {\xi}^1_{123}) - ({\xi}^3_{33} - {\xi}^1_1)  = {\xi}^2_{133} - {\xi}^1_{123} + {\xi}^1_1 = 
   d_1 {\eta}^3  \]
It follows that $M'= M / t(M) \simeq D$ is a free, thus torsion-free module defined by ${\cal{D}}'$:  \\ 
\[ \fbox{ $ ({\xi}^1, {\xi}^2, {\xi}^3) \rightarrow (d_{33}{\xi}^3 - d_1{\xi}^1 = {\eta}^1, \, d_{23}{\xi}^3 - d_1{\xi}^2 - {\xi}^3 =  {\zeta}^2, \,  d_{33}{\xi}^2 - d_{23}{\xi}^1+ {\xi}^1 = {\eta}^3) $ } \]
and parametrized by the injective operator ${\cal{D}}_{-1}: \phi \rightarrow \xi$ already defined.  \\

Indeed, we have an isomorphism $M \simeq t(M) \oplus  {M}'$ because of the following splitting :  \\
\[d_{33} \phi = {\xi}^1, \,\, d_{23} \phi - \xi = {\xi}^2  \,\,\, \Rightarrow \,\, \, d_3 \phi = d_2{\xi}^1 - d_3 {\xi}^2  \,\,\,  \Rightarrow  \,\,\,  \phi =   d_{22} {\xi}^1 - d_{23}{\xi}^2  - {\xi}^2  \]
It is {\it not at all} evident that ${M}'$ can be still defined by only two differentially independent PD equations, the first one for $({\xi}^1, {\xi}^2)$ while the second is providing ${\xi}^3$: \\
\[     \fbox{  $            d_{33} {\xi}^2 - d_{23}{\xi}^1 + {\xi}^1 = 0, \,\, \,  d_{123} {\xi}^2 - d_{122}{\xi}^1 + d_1{\xi}^2 + {\xi}^3 = 0  $  }  \]      
This result is showing that the CC operator ${\cal{D}}'_1$ of the parametrizing operator ${\cal{D}}$ may be generated by one second order CC and one third order CC which is {\it not} a differential consequence.  \\
Indeed, we have {\it now} the Janet tabular:  \\
\[ \left\{ \begin{array}{lcc}
d_{33}{\xi}^3- d_1{\xi}^1     & = & {\eta}^1 \\
d_{33}{\xi}^2 - d_{23}{\xi}^1 + {\xi}^1 & = & {\eta}^3 \\
d_{23}{\xi}^3 - d_1{\xi}^2 - {\xi}^3     &   =  &  {\eta}^2  \\
d_{13}{\xi}^2 - d_{12} {\xi}^1 + d_3 {\xi}^3 & =  &  d_2 {\eta}^1 - d_3 {\eta}^2  
\end{array} \right.
\fbox{ $  \begin{array}{ccc}
1 & 2 & 3  \\
1 & 2 & 3 \\
1 & 2 & \bullet \\
1 & \times & \bullet
\end{array} $ } \]
The lack of involutivity at $(\times)$ provides $ d_{22} {\eta}^1 - d_{23} {\eta}^2 - {\eta}^2 = d_{123}{\xi}^2  - d_{122}{\xi}^1+ d_1{\xi}^2 + {\xi}^3 $.  \\
Conversely, $ d_3(d_{123}{\xi}^2 - d_{122}{\xi}^1 +d_1 {\xi}^2 + {\xi}^3) - d_{12} (d_{33} {\xi}^2 - d_{23} {\xi}^1 + {\xi}^1) = d_{13}{\xi}^2 - d_{12} {\xi}^1 + d_3 {\xi}^3$. \\
Thus $d_{123}{\xi}^2 - d_{122}{\xi}^1 + d_{23} {\xi}^3 = 0$  and by subtraction $ {\eta}^2 = d_{23}{\xi}^3 - d_1{\xi}^2 - {\xi}^3 = 0$. We may proceed similarly for proving that we have also ${\eta}^1 = 0 $.  \\
We finally prove that $ad({\cal{D}}')$ is an injective operator and thus $ext^1(M') = 0$ in a coherent way with the fact that ${M}' \simeq D$. Indeed, multiplying the second order CC by a test function ${\lambda}^1$ and the third order CC by a test function ${\lambda}^2$, summing and integrating by parts, we obtain:  \\
\[  {\xi}^1 \rightarrow -d_{23} {\lambda}^1 + d_{122}{\lambda}^2 + {\lambda}^1 = 0,
 \, {\xi}^2 \Rightarrow d_{33} {\lambda}^1 - d_{123}{\lambda}^2 - d_1 {\lambda}^2 = 0,
  \, {\xi}^3 \Rightarrow {\lambda}^2 = 0  \]
Substituting, we obtain the second order system $d_{23} {\lambda}^1 - {\lambda}^1 = 0, d_{33}{\lambda}^1 = 0$ for ${\lambda}^1$ with an involutive symbol but which is not formally integrable. Using again crossed derivatives, we obtain successively $d_3 {\lambda}^1 = 0$, then $d_{23}{\lambda}^1 = 0$ and thus ${\lambda}^1 = 0$.  \\ 
The above striking result is providing the following two adjoint short exact sequences:  \\
\[  \fbox{  $  \begin{array}{ccccccccc}
0  & \longrightarrow  & 1 & \underset 2{\stackrel{{\cal{D}}}{\longrightarrow}} & 3 &  \underset 3{\stackrel{{\cal{D}}'_1}{\longrightarrow}} & 2 & \longrightarrow  & 0  \\
  & & & & & & & &   \\
  0  & \longleftarrow  & 1 & \underset 2{\stackrel{ad({\cal{D}})}{\longleftarrow}} & 3 &  \underset 3{\stackrel{ ad({\cal{D}}'_1)}{\longleftarrow}} & 2 & \longleftarrow  & 0  
\end{array}  $  }  \]
Apart from this example, the only other examples we know are provided by the Killing operator for the Schwarzschild and Kerr metrics with second order CC and third order ones that are not differential consequences (Compare [34] with [9].   \\  
As for the differential sequence that can be obtained for $M'$, one {\it must} adopt a different system of regular coordinates by setting {\it now} ${\bar{x}}^1 = x^1, {\bar{x}}^2 = x^1 + x^2, {\bar{x}}^3 = x^3$ in order to obtain the new second order involutive system $R'^{(1)}_2 \subset J_2(E)$ with $R'^{(1)}_2 \subset R^{(1)}_2$ and thus :  \\
\[ \left\{ \begin{array}{lcc}
d_{33}{\xi}^3- d_1{\xi}^1 - d_2 {\xi}^1    & = & 0 \\
d_{33}{\xi}^2 - d_{23}{\xi}^1 + {\xi}^1 & = & 0 \\
d_{23}{\xi}^3 - d_1{\xi}^2  - d_2 {\xi}^2 - {\xi}^3     &   =  &  0  \\
d_{23}{\xi}^2 +  d_{13} {\xi}^2 - d_{12} {\xi}^1 - d_{22}{\xi}^1+ d_3 {\xi}^3 & =  & 0  
\end{array} \right.
\fbox{ $  \begin{array}{ccc}
1 & 2 & 3  \\
1 & 2 & 3 \\
1 & 2 & \bullet \\
1 & 2 & \bullet
\end{array} $ } \]
The fundamental diagram I for $M'$ thus becomes:  \\
 \[ \fbox{  $  \begin{array}{rcccccccccccccl}
 &&&&&& 0 & & 0 & &0 & & 0 &  \\
 &&&&&& \downarrow && \downarrow && \downarrow &  & \downarrow &  \\
  && 0& \rightarrow& {\Theta}' &\stackrel{j_2}{\longrightarrow}& 26 &\stackrel{D_1}{\longrightarrow}& 58 &\stackrel{D_2}{\longrightarrow} & 45 &  \stackrel{D_3}{\longrightarrow}& 12 &\rightarrow &  0 \\
 & &&&&& \downarrow & & \downarrow & &  \parallel &  & \parallel &     \\
  & & 0 & \rightarrow & 3 & \stackrel{j_2}{\longrightarrow} & 30 & \stackrel{D_1}{\longrightarrow} & 60 &\stackrel{D_2}{\longrightarrow} & 45 &  \stackrel{D_3}{\longrightarrow} & 12 &   \rightarrow & 0 \\
  & & & & \parallel & & \downarrow  & & \downarrow  &  & \downarrow &   & \parallel &     &   \\
   0 & \rightarrow & {\Theta}' &\rightarrow & 3 & \underset 2{\stackrel{\cal{D}}{\longrightarrow} }& 4 & \underset 1{\stackrel{{\cal{D}}_1}{\longrightarrow}} & 2 &  \longrightarrow & 0 &  & 0  &  &   \\
   &&&&&& \downarrow & & \downarrow & &  &  &   &   \\
   &&&&&& 0 && 0 & & & &  &  
   \end{array}  $  }   \]    
Hence, sometimes the Janet bundles have low dimensions while the Spencer bundles have quite high dimensions but sometimes it is the contrary and there is no rule for deciding.  \\

\noindent
{\bf Example 3.3}: ({\it Macaulay II}) This example first presented by Macaulay in 1916 [31], is one of the best we know in order to study systems of {\it finite type}, that is to say for a system of order $q$ which is formally integrable (FI) and such that its symbol $g_q \neq 0$ has a prolongation $g_{q+r}$ which is vanishing for $r $ large enough. For example, in the case of the second order systems $(d_{33} y = 0, d_{23} y - d_{11} y = 0 , d_{22} y =0)$ or even $(d_{33} y - d_{11} y = 0, d_{23} y = 0, d_{22} y - d_{11} y = 0)$, we have $dim(g_2) = 3, dim(g_3) = 1, g_4 = 0 \Rightarrow dim(R_4) = 1 + 3 + 3 + 1 = 8$. As the linear system $R_4$ is homogeneous with constant coefficients, it is trivially involutive because it is FI with a trivially involutive symbol $g_4 = 0$. Hence, in both cases we already know that the Spencer sequence is isomorphic to the tensor product of the Poincar\'{e} sequence by a vector space of dimension $ 8$ generated over the constants by the eight solutions  $(1, x^1, x^2, x^3, x^1 x^2, x^1 x^3, x^2 x^3 + \frac{1}{2} (x^1)^2, x^1 x^2 x^3 + \frac{1}{6} (x^1)^3)$.      \\
\[ \fbox{  $  \begin{array}{rcccccccccccccl}
 &&&&&& 0 & & 0 & &0 & & 0 &  \\
 &&&&&& \downarrow && \downarrow && \downarrow &  & \downarrow &  \\
  && 0& \rightarrow& {\Theta} &\stackrel{j_4}{\longrightarrow}& 8  &\stackrel{D_1}{\longrightarrow}& 24 &\stackrel{D_2}{\longrightarrow} & 24   &  \stackrel{D_3}{\longrightarrow}& 8 & \rightarrow &  0 \\
 & &&&&& \downarrow & & \downarrow & &  \downarrow &  & \downarrow &     \\
  & & 0 & \rightarrow & 1 & \stackrel{j_4}{\longrightarrow} & 35 & \stackrel{D_1}{\longrightarrow} & 84  &\stackrel{D_2}{\longrightarrow} & 70 &  \stackrel{D_3}{\longrightarrow} & 20 &   \rightarrow & 0 \\
  & & & & \parallel & & \downarrow  & & \downarrow  &  & \downarrow &   & \downarrow &     &   \\
   0 & \rightarrow & {\Theta}  &\rightarrow & 1 & \stackrel{\cal{D}}{\longrightarrow} & 27 & \stackrel{{\cal{D}}_1}{\longrightarrow} & 60 & \stackrel{{\cal{D}}_2}{ \longrightarrow } & \fbox{46} &  \stackrel{{\cal{D}}_3}{\longrightarrow} & 12 & \longrightarrow  &  0  \\
   &&&&&& \downarrow & & \downarrow & & \downarrow  &  & \downarrow  &   \\
   &&&&&& 0 && 0 & & 0 & &  0 &  
   \end{array}  $  }   \]    \\
 Though the Janet sequence is formally exact, its adjoint sequence is {\it not} exact at the framed $46$. Also, the single solution $y = x^1 x^2 x^3 + \frac{1}{6} (x^1)^3$ is generating the seven other ones by differentiation.  \\
 
When $n = 2$, Macaulay also provided the second order system $d_{22} y = 0, d_{12} y - d_{11} y = 0$ with four parametric jets $(y, y_1, y_2, y_{11})$ which is such that $dim(g_2) = 1$ and $g_3 = 0$. Accordingly, the corresponding involutive system $R_3 \subset  J_3(E)$ and its Janet tabular are:  \\
\[   \left\{  \begin{array}{lcc}
d_{222} y & = & 0  \\
d_{122} y & = & 0  \\
d_{112} y & =  & 0  \\
d_{111} y & = & 0  \\
d_{22} y & + & 0  \\
d_{12} y - d_{11} y  & = & 0  
\end{array}  \right.
\fbox{  $   \begin{array}{cc}
1 & 2  \\
1 & \bullet  \\
1 & \bullet  \\
1 & \bullet  \\
\bullet & \bullet  \\
\bullet & \bullet
\end{array}  $  }  \]
We have six equations and seven CC related by two CC in the Janet sequence. Each solution is a linear combination with constant coefficients of the four solutions $
(1, x^1, x^2, x^1 x^2 + \frac{1}{2} (x^1)^2)$ and the Spencer sequence is thus isomorphic to the tensor product of the Poincar\'{e} sequence by a vector space of dimension $4$ along the fundamental diagram I:  \\

\[  \fbox{  $ \begin{array}{ccccccccccccc}  
  &&&&&& 0  & & 0  && 0 & & \\
 &&&&&& \downarrow && \downarrow && \downarrow &  &  \\
  && 0& \rightarrow  & {\Theta} &\stackrel{j_3}{\longrightarrow} & 4  &\stackrel{D_1}{\longrightarrow}& 8 &\stackrel{D_2}{\longrightarrow} & 4   &  \longrightarrow   &  0   \\
 & &&&&& \downarrow & & \downarrow & &  \downarrow &  &    \\
  & & 0 & \rightarrow & 1 & \stackrel{j_3}{\longrightarrow} & 10 & \stackrel{D_1}{\longrightarrow} & 15  &\stackrel{D_2}{\longrightarrow} & 6 &  \longrightarrow & 0  \\
  & & & & \parallel & & \downarrow  & & \downarrow  &  & \downarrow &  &  \\
   0 & \rightarrow & {\Theta}  &\rightarrow & 1 & \stackrel{\cal{D}}{\longrightarrow} & 6  & \stackrel{{\cal{D}}_1}{\longrightarrow} & 7 & \stackrel{{\cal{D}}_2}{ \longrightarrow } & 2 &  \longrightarrow  & 0   \\
  & & & & & & \downarrow & & \downarrow & & \downarrow  &  & \\
   &&&&&& 0 && 0 & & 0 &  &
   \end{array}  $  }  \]   
The interest of this example is that all computations can be provided, in particular those of the Spencer sequence. Indeed, using jet notations while setting $ (z^1 = y, z^2 = y_1, z^3 = y_2, z^4 = y_{11})$ we obtain for the new first order system $R_4 \subset J_1 (R_3) $ the eight PD equations $  ( d_1 z^1 -  z^2 = 0, d_2 z^1 - z^3 = 0, ... , d_2 z^4 = 0 ) $ and we recognize the Spencer operator $ (d_1 y - y_1, ... , d_2 y_{11} - y_{112}) $.  \\

\noindent
{\bf Example 3.4}: ({\it Cauchy versus Cosserat}): When $n = 2, 3$ and we use the group of rigid motions with the standard Euclidean metric $\omega$ in elasticity or when $n = 4$ and we use the Minkowski metric in special relativity, a {\it first but major} comment is that the Killing operator is not involutive because it is finite type with $dim(g_1) = n(n-1)/2$ but $ g_2 = 0$. Accordingly, the Killing system $R_1 \subset  J_1(T)$ is {\it not} involutive even though it is formally integrable because it is homogeneous. We {\it must} therefore use its first prolongation $R_2 \subset J_2(T)$ defined as follows after introducing the Christoffel symbols $\gamma$, even if they are of course trivially vanishing in this case. For a later purpose, we also present the conformal Killing equations for $n \geq 3$ that depend on an arbitrary function $A$ and an arbitrary 1-form $A_i d x^i$ with $(n+1)(n+2)/2$ parameter introduced by H. Weyl in 1918 [30]:  \\
\[  \left\{ \begin{array}{cl}
  {\Omega}_{ij} \equiv & {\omega}_{rj} d_i {\xi}^r + {\omega}_{ir} d_j {\xi}^r + {\xi}^r {\partial}_r {\omega}_{ij} = 2\, A      \\
 {\Gamma}^k_{ij} \equiv  & d_{ij} {\xi}^k + {\gamma}^k_{rj} d_i {\xi}^r  + {\gamma}^k_{ir} d_j {\xi}^r  - {\gamma}^r_{ij} d_r {\xi}^k + 
 {\xi}^r {\partial}_r {\gamma}^k_{ij} = {\delta}^k_i A_J + {\delta}^k_j A_i - {\omega}^{kr} {\omega}_{ij} A_r      
 \end{array}  \right.    \]
In the classical Killing case, if ${\xi}_1 = ({\xi}^k, {\xi}^k_i) \in R_1$, we have ${\omega}_{rj}(d_i {\xi}^r - {\xi}^r_i) + {\omega}_{ir}(d_j {\xi}^r - {\xi}^r_j) = {\Omega}_{ij}$ and $\Omega \in S_2T^* \subset T^* \otimes T^* \simeq C_1$. Also, the Spencer sequence is the tensor product of the Poincar\'{e} sequence for the exterior derivative by the lie algebra of dimension $n(n + 1)/2 (n \,\, translations + (n(n - 1)/2 \,\, rotations)$ and we obtain for $n = 2$:  \\
\[  \fbox{  $ \begin{array}{ccccccccccccc}  
  &&&&&& 0  & & 0  && 0 & & \\
 &&&&&& \downarrow && \downarrow && \downarrow &  &  \\
  && 0& \rightarrow  & {\Theta} &\stackrel{j_2}{\longrightarrow} & 3  &\stackrel{D_1}{\longrightarrow}& 6 &\stackrel{D_2}{\longrightarrow} & 3   &  \longrightarrow   &  0   \\
 & &&&&& \downarrow & & \downarrow & &  \downarrow &  &    \\
  & & 0 & \rightarrow & 2 & \stackrel{j_2}{\longrightarrow} & 12 & \stackrel{D_1}{\longrightarrow} & 16  &\stackrel{D_2}{\longrightarrow} & 6 &  \longrightarrow & 0  \\
  & & & & \parallel & & \downarrow  & & \downarrow  &  & \downarrow &  &  \\
   0 & \rightarrow & {\Theta}  &\rightarrow & 2 & \stackrel{\cal{D}}{\longrightarrow} & 9  & \stackrel{{\cal{D}}_1}{\longrightarrow} & 10 & \stackrel{{\cal{D}}_2}{ \longrightarrow } & 3 &  \longrightarrow  & 0   \\
  & & & & & & \downarrow & & \downarrow & & \downarrow  &  & \\
   &&&&&& 0 && 0 & & 0 &  &
   \end{array}  $  }  \]   
Though the usual mechanical equations to be found in any textbook are:  \\
\[   \fbox{  $   0  \longrightarrow  \Theta  \longrightarrow  2  \underset 1{\stackrel{Killing}{\longrightarrow }}  3  \underset 2{\stackrel{Riemann}{\longrightarrow}} 1  \longrightarrow  0  $  }  \]
but the last vector bundle of dimension $1$ has {\it strictly nothing to do with a force} contrary to the claims in [4] and [5] as we have the only well known second order CC:  \\
\[  \fbox{   $ d_{22} {\Omega}_{11} + d_{11} {\Omega}_{22} - 2 \, d_{12} {\Omega}_{12} = 0   $  }  \]

Similarly, when $ n = 3$, we obtain:  \\
\[  \fbox{  $    \begin{array}{rcccccccccccccl}
 &&&&&& 0 & & 0 & & 0 & & 0 & & \\
 &&&&&& \downarrow & & \downarrow & & \downarrow &  & \downarrow & & \\
  && 0 & \longrightarrow  & \Theta &\stackrel{j_2}{\longrightarrow}& 6 &\stackrel{D_1}{\longrightarrow}& 18 &\stackrel{D_2}{\longrightarrow} & 18 &  \stackrel{D_3}{\longrightarrow} & 6 &\longrightarrow &  0 \\
 & &&&&& \downarrow & & \downarrow & &  \downarrow &  & \downarrow  &  &   \\
  & & 0 & \longrightarrow & 3 & \stackrel{j_2}{\longrightarrow} & 30 & \stackrel{D_1}{\longrightarrow} & 60 &\stackrel{D_2}{\longrightarrow} & 45 &  \stackrel{D_3}{\longrightarrow} & 12 &   \longrightarrow & 0 \\
  & & & & \parallel & & \downarrow  & & \downarrow  &  & \downarrow &   & \downarrow &     &  \\
   0 & \longrightarrow & \Theta &\longrightarrow & 3 & \stackrel{{\cal{D}}}{\longrightarrow} & 24 & \stackrel{{\cal{D}}_1}{\longrightarrow} & 42 &  \stackrel{{\cal{D}}_2}{\longrightarrow} & 27 &    
   \stackrel{{\cal{D}}_3}{\longrightarrow} & 6  & \rightarrow  &  0  \\
   &&&&&& \downarrow & & \downarrow & & \downarrow &  & \downarrow  &  &  \\
   &&&&&& 0 && 0 & & 0 & & 0  &  &
   \end{array}  $  }    \]
Let us compare this result to the general one known for a flat metric while introducing the adjoint operators: $Cauchy = ad(Killing), Beltrami = ad(Riemann), Lanczos = ad(Banchi) $ already introduced in the first section.  When $n = 2$, setting $Airy = ad(Riemann)$, we obtain:  \\
\[ \fbox{  $  \begin{array}{ccccccccccc}
& & 2 &\underset 1{\stackrel{Killing}{\longrightarrow}}&3&\underset 2 {\stackrel{Riemann}{\longrightarrow}}& 1 & \longrightarrow  &  0  \\
 & & & &  &  &  &  &  &  &  \\
 0 & \longleftarrow & 2 & \underset 1{ \stackrel{Cauchy}{\longleftarrow}} & 3 & \underset 2{\stackrel{Airy}{\longleftarrow} } & 1 & &   
\end{array} $  }  \]  

Similarly, when $n = 3$, we obtain the standard sequence and its adjoint sequence, both being formally exact:  \\
\[ \fbox{  $  \begin{array}{ccccccccccccc}
& & 3 &\underset 1{\stackrel{Killing}{\longrightarrow}}&6&\underset 2 {\stackrel{Riemann}{\longrightarrow}}& 6 & \underset 1 { \stackrel{Bianchi}{\longrightarrow}}&3 & \longrightarrow & 0 \\
 & & & &  &  &  &  &  &  & & & \\
 0 & \longleftarrow & 3 & \underset 1{ \stackrel{Cauchy}{\longleftarrow}} & 6 & \underset 2{\stackrel{Beltrami}{\longleftarrow} } & 6 & \underset 1{\stackrel{Lanczos}{\longleftarrow} }& 3 & &   
\end{array} $  }  \]  
The confusion arising in a certain mechanical literature today is of a multiple nature:   \\
1) The only value of $n$ for which $n^2(n^2 - 1)/12 = n(n+1)/2 $ is {\it unhappily} $n = 3$.  \\
2)  We have shown that the Beltrami parametrization is {\it exactly} the $Einstein$ operator which is self-adjoint [2].   \\
3)  Though we have provided all the explicit computations, it is not still acknowledged that the $Lanczos$ operator is indeed the formal adjoint of the $Bianchi$ operator and is also parametrizing the $Beltrami$ operator [34].  \\
4) The use of the algebroid bracket is not known because it depends on the Spencer operator and we have proved in [35] that the group of invariance of a metric is much more important than the metic itself, contrary to what is claimed in [9].  \\
5) It is a {\it pure chance} that the $Beltrami $ operators is isomorphic to a self-adjoint operator:  \\
\[  \fbox{  $  2 \left(   \begin{array}{r}
E_{11}  \\
2 E_{12}  \\
2 E_{13}  \\
E_{22}  \\
2 E_{23}  \\
E_{33}
\end{array} \right)   =
   \left(  \begin{array}{cccccc}
 0 & 0 & 0 & - d_{33} &   2d_{23} &  - d_{22} \\
 0 &  2d_{33} & - 2d_{23} & 0 & - 2d_{13} &  2d_{12}  \\
 0 & - 2d_{23} &  2d_{22} &  2d_{13} & - 2d_{12} & 0 \\
 - d_{33}& 0 &  2 d_{13} & 0 & 0 &  - d_{11}  \\
  2d_{23} & - 2d_{13} & - 2d_{12}& 0 &  2d_{11} & 0 \\
  - d_{22} &  2 d_{12} & 0 & - d_{11}& 0 & 0 
 \end{array} \right)     
 \left(  \begin{array}{c}
 {\Omega}_{11}  \\
 {\Omega}_{12}  \\
 {\Omega}_{13}  \\
 {\Omega}_{22}  \\
 {\Omega}_{23}  \\
{\Omega}_{33}  
\end{array} \right) $  }    \]
We obtain thus the so-called  "{\bf divergence} " condition ${\omega}^{rs} d_r E_{sj} = 0$ if we take out the factor "2" in the rows for $(E_{12}, E_{13}, E_{23})$ but the need for using this factor is probably the reason for which nobody knows that the $Beltrami$ operator, which is in fact the $Einstein$ operator up to this factor, is self-adjoint. In actual practice, linearizing the {\it Ricci} tensor  over the Euclidean metric when $n = 3$ or the Minkowski metric when $n = 4$, we obtain the usual second order homogeneous {\it Ricci} operator $({\Omega}_{ij}) \rightarrow (R_{ij}): S_2 T^* \rightarrow S_2T^*$ with $4$ terms [2]:  \\
\[  \fbox{  $ 2 R_{ij}= {\omega}^{rs}(d_{rs}{\Omega}_{ij}+ d_{ij}{\Omega}_{rs} - d_{ri}{\Omega}_{sj} - d_{sj}{\Omega}_{ri})   \,\, \Rightarrow \,\, E_{ij} = R_{ij} - \frac{1}{2} {\omega}_{ij} {\omega}^{rs} R_{rs}  $  } \]
and the real reason for introducing this factor is that ${\sigma}^{ij} {\Omega}_{ij} = {\sigma}^{11} {\Omega}_{11} + 2 {\sigma}^{12} {\Omega}_{12} + {\sigma}^{22} {\Omega}_{22} + ... $.  \\
Let us prove that the gravitational waves equations are just the formal adjoint of the linearized $Ricci$ operator which is thus going " {\it backwards} ", that is from right to left. \\ 
For this, introducing the test functions density $({\lambda}^{ij})$, we get:  \\
\[  2 \,  {\lambda}^{ij} R_{ij}={\omega}^{rs} {\lambda}^{ij} (d_{rs}{\Omega}_{ij}+ d_{ij}{\Omega}_{rs} - d_{ri}{\Omega}_{sj} - d_{sj}{\Omega}_{ri}) \]
Integrating by parts while setting as usual $\Box = {\omega}^{rs}d_{rs}$ and exchanging the dumb indices, we get for the {\it stress} tensor density $({\sigma}^{rs}) \in {\wedge}^n T^* \otimes S_2T$, namely the factor of ${\Omega}_{rs}$ in continuum mechanics:  \\
\[  \fbox{ $  {\omega}^{ij} d_{ij} {\lambda}^{rs} + {\omega}^{rs}d_{ij}{\lambda}^{ij} - {\omega}^{sj}d_{ij}{\lambda}^{ri} - {\omega}^{ri}d_{ij}{\lambda}^{sj} = {\sigma}^{rs}  $  }   \]
that is " {\it exactly} " the equations of the gravitational waves (GW) leading to the identities [2, 3]:   \\
\[ \fbox{ $ d_r {\sigma}^{rs} \equiv {\omega}^{ij} d_{rij} {\lambda}^{rs} + {\omega}^{rs}d_{rij} {\lambda}^{ij} - {\omega}^{sj} d_{rij} {\lambda}^{ri} - {\omega}^{ri} d_{rij} {\lambda}^{sj} = 0 $ } \]
with absolutely no need to set $d_i{\lambda}^{ij} = 0$ and the adjoint sequences when $n = 4$:  \\
 \[  \fbox{  $  \begin{array}{rccccl}
  &4 & \stackrel{Killing}{\longrightarrow } & 10 & \stackrel{Ricci}{\longrightarrow}& 10  \\
   &  &  &  &  &    \\
0 \leftarrow & 4 & \stackrel{Cauchy}{\longleftarrow} & 10 &\stackrel{ad(Ricci)}{\longleftarrow} & 10 
\end{array}   $  }   \]  
without any reference to the $Bianchi$ operator and the induced $div$ operator or even to the $Einstein$ operator, along with the following operator and its adjoint, in which the respective columns explain the parametrization of $({\sigma}^{11}, 2 {\sigma}^{12}, 2 {\sigma}^{13}, {\sigma}^{22}, 2 {\sigma}^{23}, {\sigma}^{33})$ by means of the 6 stress functions $(\lambda)$ \\
 \[  \fbox{  $  2 \left(   \begin{array}{r}
R_{11}  \\
R_{12}  \\
R_{13}  \\
R_{22}  \\
R_{23}  \\
R_{33}
\end{array} \right)   =
   \left(  \begin{array}{cccccc}
 d_{22} + d_{33}  & - 2 d_{12} & - 2 d_{13} & d_{11} &  0  &  d_{11} \\
 0 &  d_{33} & - d_{23} & 0 & - d_{13} &  d_{12}  \\
 0 & - d_{23} &  d_{22} &  d_{13} & - d_{12} & 0 \\
 d_{22} & - 2 d_{12} &  0 & d_{11} + d_{33} & - 2 d_{23} & d_{22}  \\
  d_{23} & - d_{13} & - d_{12}& 0 &  d_{11} & 0 \\
  d_{33} &  0 & - 2 d_{13} & d_{33} & - 2 d_{23} & d_{11} + d_{22}
 \end{array} \right)     
 \left(  \begin{array}{r}
 {\Omega}_{11}  \\
 {\Omega}_{12}  \\
 {\Omega}_{13}  \\
 {\Omega}_{22}  \\
 {\Omega}_{23}  \\
{\Omega}_{33}  
\end{array} \right) $  }    \]
This result explains the confusion done by certain mechanicians today because, as we already said, the top sequence is only formally exact when $n = 3$ by chance but is {\it not at all} \,  formally exact when $n = 4$. Accordingly, we do still believe that Einstein took his inspiration in the work of Beltrami but without quoting him and both doing the same confusion between stress and stress functions as the comparison needs no comment [2, 3]. \\

We have thus only obtained "{\it a} " parametrization of the Cauchy operator by means of certain stress functions like in the cases of the $Airy$, $Beltrami$ or $Einstein$ parametrizations.  However, there may be other minimal parametriztions discovered by J. C. Maxwell, G. Morera and even J.-F. Pommaret [2, 36], for example:  \\
 \[  \fbox{  $  \begin{array}{cccccccc}
  & 3 & \stackrel{Killing}{\longrightarrow } & 6 & \longrightarrow  & 3  & \longrightarrow  & 0   \\
   &  &  &  &  &    \\
0 \leftarrow & 3 & \stackrel{Cauchy}{\longleftarrow} & 6 &\stackrel{Maxwell}{\longleftarrow} & 3 & 
\end{array}   $  }   \]   
in which the  minimum parametrizatio is the adjoint of the operator (care to the factor "2" !):  \\
\[  \fbox{  $   \left\{ \begin{array}{ccc}
A & \rightarrow  & E_{11} =  d_{33} {\Omega}_{22} + d_{22} {\Omega}_{33}  - 2 d_{23} {\Omega}_{23} \\
B & \rightarrow & E_{22} = d_{33} {\Omega}_{11} + d_{11} {\Omega}_{33} - 2 d_{13} {\Omega}_{13} \\
C & \rightarrow & E_{33} = d_{22} {\Omega}_{11} + d_{11} {\Omega}_{22} - 2 d_{12} {\Omega}_{12}
 \end{array}  \right.   $  }  \]
We should obtain similarly $(E_{12}, E_{13}, E_{23})$ for Morera and $(E_{11}, E_{12}, E_{22})$ for Pommaret. More generally, any choice of three differentially independent components of the $Einstein$ or  $Ricci$ operator could be used but we have not ben able to find any reference on this result. When I understood in 1995 that GR was only a way to parametrize the $Cauchy = ad(Killing)$ operator, it seemed quite surprising that the construction of the $Einstein$ operator from the $Riemann$ or $Ricci$ operator was not invertible when $n = 2$, making impossible to recover the Airy parametrization. In fact, in this case, one obtains easily $R_{12} = 0, R_{11} = R_{22} \Rightarrow   {\lambda}^{ij}R_{ij} = \phi (d_{22} {\Omega}_{11} + d_{11} {\Omega}_{22} - 2 d_{12} {\Omega}_{12})$ with $2 \,  \phi = ({\lambda}^{11} + {\lambda}^{22} )$ and $\phi$ can be considered as the Airy test function providing the parametrization after an  integration by parts.  \\
We have thus proved that the Cosserat first order field equations are nothing else than $D_1$ with $ n(n + 1)/2$ components and $n^2(n^2 - 1)/4$ CC provided by $D_2$ in a coherent way with the only reference we know on this result (See [25] p 79 and 80 for the 18 explicit CC when $n = 3$). The Cosserat stress and couple-stress equations are {\it exactly} described by $ad(D_1)$ and can be parametrized by $ad(D_2)$, a result showing why we claimed in 1983 [22] that the Spencer operator is providing the deep "{\it secret} " of the Cosserat elasticity theory but still not taken into account (Compare to [27, 28]). We have also presented the corresponding nonlinear version brought by the nonlinear Spencer sequence and the reader may refer to our book chapter [26] for more technical details.  \\

Finally, looking at the equations defining the conformal group, we have the only additional nonzero sections $ {\xi}^r_r = n A, {\xi}^r_{ri} = n A_i$ because ${\xi}^r_{rij} = 0$. We have thus an induced additional Spencer operator of the form $d: (A, A_i, 0) \rightarrow ({\partial}_i A - A_i, {\partial}_i A_j - 0)$ and a reason for using the factor "2" in the Killing equations. Using the same methods allowing to find the Cosserat equations, tensoring $({\partial}_i A- A_i, {\partial}_i A_j - {\partial}_j A_i)$ by $({\cal{J}}^i, {\cal{F}}^{ij})$ and integrating by parts, we obtain both the second set of Maxwell equations and the conservation of electric current, solving thus the dream of Weyl. Such a result is coherent with the so-called {\it virial equation} because the Maxwell impulsion energy tensor is known to be traceless. As the second term can be obtained by crossed derivatives from the first because ${\partial}_i ({\partial}_j A - A_j) - {\partial}_j ({\partial}_i A - A_i) + ({\partial}_i A_j - {\partial}_j A_i ) = 0$, it follows that the formally exact Spencer sequence for the conformal Killing equations projects onto the the standard Poincar\'{e} sequence which is formally exact but with a shift by one step as $C_0 = R_3$ is projecting onto $(A_i d x^i) \in T^*$, $C_1$ is thus projecting onto $T^* \otimes T^*$ and thus on ${\wedge}^2 T^*$ by applying $\delta$ and so on. There is thus no conceptual difference between the Cosserat equations and the Maxwell-Weyl equations, a way to unify the finite elements of elasticity and electromagnetism (See [3] for more details and look at the photo-elastic beam in [37]). It is important to point out the new part plaid by the $n$ nonlinear conformal transformations called {\it elations} by E. Cartan in 1922.  \\

\noindent
{\bf Example 3.5}: ({\it Janet}) When the given system is not FI , things may be much more difficult. For example, with $n = 3, m = 1, q = 2$ and $K = \mathbb{Q }(x)$ in the Janet example made by two second order PD equations $(d_{33} y - x^2 d_{11} y = 0, d_ {22} y = 0)$, it is rather easy to find one third order CC $A = 0$ and one sixth order CC $B = 0$ which is not a differential consequence, both with a single fourth order CC $ d_{3333} A - 2 x^2 d_{1133} A +(x^2)^2 d_{1111} A - 2 d_2 B = 0$ between $A$ and $B$ but it is {\it highly not evident} that the differential sequence and corresponding resolution of the differential module $M$:  \\
\[  \fbox{  $   0 \longrightarrow \Theta \longrightarrow 1  \underset 2{\stackrel{{\cal{D}}}{\longrightarrow}}  2 \underset 6{\stackrel{{\cal{D}}_1}{\longrightarrow}} 2 \underset 4{\stackrel{{\cal{D}}_2}{\longrightarrow}} 1 \longrightarrow  0 \,\,\,  \Leftrightarrow \,\,\,  0 \rightarrow D \rightarrow D^2 \rightarrow D^2 \rightarrow  D \rightarrow  M \rightarrow 0   $  } \]
is a formally exact differential sequence in which each operator is generating the CC of the previous one, even though the Euler-Poincar\'{e} characteristic is indeed $1 -2 + 2 -1 = rk_D(M) = 0$. Finally, it is also {\it absolutely not evident} that the corresponding FI system is $R^{(2)}_5$  with only 12 parametric jets $(y, y_1, y_2, y_3, y_{11}, y_{12}, y_{13}, y_{23}, y_{111}, y_{113}, y_{123}, y_{1113})$ and vanishing symbol of order 5. It is even more striking that the space of solutions is a vector space over the constants generated by 12 linearly independent solutions. As above, the Spencer sequence is the tensor product of the Poincar\'{e} sequence by {\it this} vector space of dimension 12 over the field of constants which is $\mathbb{Q}$ and the Janet sequence may be obtained by quotient with Janet bundles of very high dimensions indeed (See [13, 15] for all the details of the full study).  \\
In this framework of multiple crossed derivatives, the concept of {\it section} is not easy to grasp unless the final involutive form of the system is obtained. For example, it is not evident that we have {\it both} $y_{112} = 0$ {\it and} $y_{233} - y_{11} = 0$ but also $y_{333} - x^2 y_{113} = 0$ leading to the highest modular equations $y_{1333} - x^2 y_{1113} = 0$ and $y_{12333} - y_{1113} = 0$ because $y_{1113}$ is the highest arbitrary parametric jet in the list. This means that, if we cancel all the parametric jets but $y_{1113}$ that we set equal to $1$, we {\it must} set $y_{1333} = x^2$ {\it and} $y_{12333} = 1$. Then, applying $d_1$ and $d_3$, we reach $y_{33} - x^2 y_{11} = 0$ but also $y_{233} - y_{11} = 0$ in a coherent way while using the Spencer operator to decrease the order by one.  \\

 \noindent
 {\bf Example 3.6}: ({\it Contact transformations}) When $n = 3$, we may introduce the so-called {\it contact} 1-form $\alpha = d x^1 -x^3 d x^2\in T^*$ with $d \alpha = d x^2 \wedge d x^3 \in {\wedge}^2 T^*$ and thus $\alpha \wedge d \alpha = d x^1 \wedge d x^2 \wedge d x^3 = d x$ with $d y = \Delta d x$. The Lie pseudogroup $\Gamma$ of contact transformations is transforming $\alpha$ up to a function factor ad is thus defined by eliminating this factor from the first order system $j_1(f)^{-1}(\alpha) = {\rho}(x)\alpha$. We have $j_1(f)^{-1} (d \alpha) = \rho d \alpha + (d \rho) \wedge \alpha$ and thus $j_1(f)(\alpha \wedge d \alpha) = (\rho)^2 (\alpha \wedge d \alpha)$. It follows that the geometric object preserved by $\Gamma$ is a 1-form {\it density} transforming like a 1-form but up to the square root of the Jacobian determinant $\Delta$. The corresponding geometric object is a $1$-form density $\omega$ leading to the system of infinitesimal Lie equations in Medolaghi form:  \\
\[    \fbox{  $    {\Omega}_i\equiv ( {\cal{L}}(\xi)\omega)_i \equiv {\omega}_r d_i{\xi}^r - \frac{1}{2}{\omega}_i d_r{\xi}^r + {\xi}^r{\partial}_r{\omega}_i=0  $ } \]
and to the {\it only} Vessiot structure equation, still not known after 125 years:  \\
\[  \fbox{  $       {\omega}_1({\partial}_2{\omega}_3- {\partial}_3{\omega}_2) +   {\omega}_2({\partial}_3{\omega}_1- {\partial}_1{\omega}_3) +  {\omega}_3({\partial}_1{\omega}_2- {\partial}_2{\omega}_3)=c  $  } \]
with the {\it only} structure constant $c$. In the present contact situation, we may choose 
$\omega=(1, -x^3,0)$ and get $c=1$ but we may also choose $\omega=(1,0,0)$ and get $c=0$, these two choices both bringing an involutive system. Let us prove that the situation is completely different in the two cases.  \\
In the present contact situation, we have: \\
\[   {\Omega}_1\equiv  \frac{1}{2} ( d_1{\xi}^1 - d_2 {\xi}^2 - d_3 {\xi}^3) - x^3 d_1 {\xi}^2 = 0, {\Omega}_2 \equiv \frac{x^3}{2}( d_3 {\xi}^3 - d_2 {\xi}_2 + d_1 {\xi}^1, 
{\Omega}_3 \equiv d_3 {\xi}^1 - x^3 d_3 {\xi}^2 = 0              \]
with the only CC operator ${\cal{D}}_1$ defined by: $ C  \equiv (d_2 {\Omega}_3 - d_3 {\Omega}_2) - x^3 (d_3 {\Omega}_1 - d_1 {\Omega}_3) + {\Omega}_1 = 0  $ .  \\
Multiplying by a test function $\lambda$, we obtain the injective operator $ad({\cal{D}}_1)$:  \\
\[  {\Omega}_1 \rightarrow  x^3 d_3 \lambda  + 3 \lambda = {\mu}^1, {\Omega}_2 \rightarrow  d_3 \lambda = {\mu}^3, - D_2 \lambda - x^3 \lambda = {\mu}^3  \,\, 
\Rightarrow  \,\,   2 \lambda  = {\mu}^1 - x^3 {\mu}^1  \]
After a painful substitution, we discover that $ad({\cal{D}})$ generates {\it exactly} the three CC of $ad({\cal{D}}_1)$ and obtain the differential double duality picture: \\
\[ \fbox{  $   \begin{array}{ccccccc}
 \xi  & \stackrel{{\cal{D}}}{\longrightarrow} & \Omega  & \stackrel{{\cal{D}}_1}{\longrightarrow} & C  & \longrightarrow  & 0   \\
   &  &  &  &  &  &  \\  
\nu  & \stackrel{ad({\cal{D}})}{\longleftarrow} & \mu  & \stackrel{ad({\cal{D}}_1)}{\longleftarrow}  &  \lambda  &  \longleftarrow & 0  
\end{array} $  }   \]
Going on this way, one can find an injective parametrization of ${\cal{D}}$ by the operator ${\cal{D}}_{-1}$: \\
\[  - x^3 d_3 \phi + \phi = {\xi}^1, \,\, - d_3 \phi = {\xi}^2, \,\, d_2 \phi + x^3 d_1 \phi = {\xi}^3 \,\, \Rightarrow  \,\, \fbox{ $ {\xi}^1 - x^3 {\xi}^2 = \phi  $ }  \]
producing an isomorphism $M \simeq D$ showing that $M$ is free and thus torsion-free.  \\

Using finally the same procedure for $\omega = (1, 0, 0)$, we obtain the new infinitesimal Medolaghi equations:  \\
\[ {\Omega}_1\equiv  \frac{1}{2} ( d_1{\xi}^1 - d_2 {\xi}^2 - d_3 {\xi}^3) = 0, \,\, {\Omega}_2 \equiv  d_2 {\xi}^1 = 0, \,\, {\Omega}_3 \equiv  d_3 {\xi}^1 =0  \]
having the only CC $d_2 {\Omega}_3 - d_3 {\Omega}_2 = 0$.  \\
Multiplying the three previous equations by the three test functions $\mu$, the only CC by the test function $\lambda$ and integrating by parts, we get the adjoint operators:    \\
\[    0= {\mu}^1, \,\,  d_3\lambda= {\mu}^2, \,\, - d_2\lambda={\mu}^3   \]
\[ d_1{\mu}^1 - d_2{\mu}^2 - d_3{\mu}^3 = {\nu}^1, \,\, - d_2{\mu}^1= {\nu}^2, \,\, - d_3{\mu}^1= {\nu}^3 \]
It follows that $0\neq D{\xi}^1 =t(M) \subset M$ with a strict inclusion and ${ext}^1(M)\neq 0$. Similarly, $ker(ad({\cal{D}}_1))$ is defined by $d_2\lambda=0, d_3\lambda=0$ and thus ${ext}^2(M)\neq 0$.  \\
The differential double duality picture becomes:  \\
 \[ \fbox{  $   \begin{array}{ccccccc}
 \xi  & \stackrel{{\cal{D}}}{\longrightarrow} & \Omega  & \stackrel{{\cal{D}}_1}{\longrightarrow} & C  & \longrightarrow  & 0   \\
   &  &  &  &  &  &  \\  
\nu  & \stackrel{ad({\cal{D}})}{\longleftarrow} & \fbox{ $ \mu $ } & \stackrel{ad({\cal{D}}_1)}{\longleftarrow}  &  \lambda  &  &   
\end{array} $  }   \]
and the adjoint sequence is not even exact at $\fbox{ $\mu $ } $.  \\                                                                                                                                                                                                                                                
More generally, linearizing the only Vessiot structure equation, we get the CC operator ${\cal{D}}_1$ and the corresponding system ${\cal{D}}_1 \Omega=0$ as:  \\
\[   {\omega}_1(d_2{\Omega}_3- d_3{\Omega}_2) +   {\omega}_2(d_3{\Omega}_1- d_1{\Omega}_3) +  {\omega}_3(d_1{\Omega}_2  - d_2{\Omega}_1) \]
\[+ ({\partial}_2{\omega}_3- {\partial}_3{\omega}_2) {\Omega}_1 
  + ({\partial}_3{\omega}_1- {\partial}_1{\omega}_3) {\Omega}_2+  ({\partial}_1{\omega}_2- {\partial}_2{\omega}_3) {\Omega}_3=0   \]
Multiplying on the left by the test function $\lambda$ and integrating by parts, we get the operator $ad({\cal{D}}_1)$ in the form:  \\
\[   \left\{   \begin{array}{lccl}
{\Omega}_1 \rightarrow  & {\omega}_3{\partial}_2\lambda - {\omega}_2 {\partial}_3\lambda + 2({\partial}_2{\omega}_3 - {\partial}_3 {\omega}_2)\lambda & = {\mu}^1  \\
{\Omega}_2 \rightarrow  & {\omega}_1{\partial}_3\lambda - {\omega}_3 {\partial}_1\lambda + 2({\partial}_3{\omega}_1 - {\partial}_1 {\omega}_3)\lambda & = {\mu}^2  \\
{\Omega}_3 \rightarrow  & {\omega}_2{\partial}_1\lambda - {\omega}_1 {\partial}_2\lambda + 2({\partial}_1{\omega}_2 - {\partial}_2 {\omega}_1)\lambda & = {\mu}^3  \\
\end{array} \right. \Rightarrow  \fbox{  $ 2 \, c \, \lambda = {\omega}_i {\mu}^i $  }   \]
This crucial formula is showing how the previous sequences are {\it essentially} depending on the Vessiot structure constant $c$. Indeed, if $c\neq 0$, then $\mu=0 \Rightarrow \lambda =0$ and the operator $ad({\cal{D}}_1)$ is injective. This is the case when $\omega =(1,-x^3,0)\Rightarrow c=1  \Rightarrow \lambda =0$. On the contrary, if $c=0$, then the operator $ad({\cal{D}}_1)$ may not be injective as can be seen by choosing $\omega=(1,0,0)$. Indeed, in this case we get a kernel defined by ${\partial}_3\lambda=0, {\partial}_2\lambda=0$.  \\  
 A similar situation may be found with the metrics having constant Riemannian curvature through a constant $c$ as above [13, 14, 19, 39]. \\

\noindent
{\bf 4) CONCLUSION }   \\  
   
{\it Once upon a time}, being a fresh seventeen years old student in a State college of Paris, I found in a nearby small used books store run by a friendly old Lady, a strange book written by two brothers on the group theoretical foundation of elasticity, so filled up with formulas that I was only able to look at the Introduction. The idea was that all the mechanical equations should only depend on the group of rigid motions in space and eventually on certain specific coefficients that should be known from experiments. I had at once the feeling that this book was containing a "{\it secret} " and bought it for almost nothing. In 1970 I decided to become a visiting student of D.C. Spencer for a few months in Princeton University and forgot about it. One day of 1983, while  correcting the proofs of my second book on {\it differential Galois theory}, I opened it and discovered that, if Spencer should have asked one of his students to work out the linear and nonlinear Spencer sequences for the group of rigid motions of space considered as a Lie pseudogroup, the student should have recovered {\it one by one} all the formulas of the book. This was the reason for which all the operators involved were first order, contrary to the second order $Riemann$ operator I was teaching myself to young students in civil engineering schools.  \\

My second chance has been to realize photo-elastic experiences in a transparent plastic beam, testing myself the phenomenological laws discovered by J.C. Maxwell who was fascinated by the coupling phenomenas existing between elasticity and electromagnetism while looking for minimum parametrizations of the Cauchy stress equations [2, 36]. it became my dream to unify the finite elements methods used {\it separately but similarly} for elasticity and electromagnetism along the way pioneered by H. Weyl in his book "{\it Space, Time, Matter} " that has been on my table during many years [30].  \\ 
 
In addition,  thanks to the knowledge of commutative algebra that I had to learn when I was writing the 1983 book on differential Galois theory, it became clear to me that differential methods could also be used when studying systems of purely algebraic equations by transforming them into systems of PD equations in one unknown, an idea that led to {\it Pommaret bases}. Meanwhile, I found the book "{\it The Algebraic Theory of Modular Systems}" written by F.S. Macaulay in 1916 [31]. I understood fast the importance of the many explicit examples that can be found in this book but it has been much more difficult for me to understand the last chapters on the so-called {\it inverse systems}, particularly because Macaulay was only concerned with systems with constant coefficients, that is {\it a situation in which the main part of the Spencer operator just disappears}.  \\ 
   
The main difference between the Poincar\'{e} sequence and any other involutive Janet sequence, for example the so-scalled Killing sequence, is that in the first case the {\it gradient} operator is an homogeneous operator with a vanishing symbol and is thus trivially involutive while, in the second we have $dim(g_1) = n(n-1)/2$ and $g_1$ {\it cannot}  be involutive because  $g_2 = 0$ is trivially involutive but {\it one} prolongation must be done. We notice that the succession of the exterior products is a straitforward consequence of the exactness of the "canonical" $\delta$-sequence that may be used inductively to introduce them successively, step one with $T^* \otimes {\wedge}^0 T^* \simeq T^*= {\wedge}^1 T^*$, step two with the short exact sequence $0 \rightarrow S_2 T^* \stackrel{\delta}{\longrightarrow} T^* \otimes T^* \stackrel{\delta}{\longrightarrow}  {\wedge}^2 T^* \rightarrow 0$, step three with the long exact sequence $ 0  \rightarrow S_3 T^* \stackrel{\delta}{\longrightarrow} T^* \otimes S_2 T^* \stackrel{\delta}{\longrightarrow} {\wedge}^2 T^* \otimes T^* \stackrel{\delta}{\longrightarrow} {\wedge}^3 T^* \rightarrow 0$, using each time the last term and so on till ${\wedge}^n T^*$. However, in the case of the conformal group also defined by a first order system when $n \geq 3$, we have now $dim({ \hat{g}}_1) = (n (n - 1)/2) + 1$, $dim({\hat{g}}_2) = n$, $dim({\hat{g}}_3) =  0$, a great difference indeed explaining why nobody has been able to use this group, including Weyl ... because the analogue of the Bianchi operator is now of order two, but who knows ! [38]. We also consider that the {\it fact} that people usually refer to the 1961 paper by Calabi just means that people don't know the work of Vessiot in ... 1903 who is the first to have introduced a general scheme for geometric objects both with the way to linearize it or to  use it for the differential Galois theory in 1904, a result for which he did receive the " Grand Prix de l'Acad\'{e}mie des Sciences ".  We also point out the {\it fact} that after more than 120 years, only the Riemann example with one Vessiot structure constant is known [19, 39]. \\

The most interesting and striking result has been to use {\it the same sequence}, namely the Spencer sequence and {\it not} the Vessiot, Janet, Beltrami, Eisenhart, Killing, Calabi, ... usual mechanical sequence (that I have been teaching during twenty five years !) in order to prove that there is thus no conceptual difference between the Cosserat stress + couple-stress equations (translations + rotations), the "virial " equation (dilatation) and the Maxwell/Weyl equations (elations), the only difference coming from the increase of the uderlying group involved, respectively with $N = n + n(n - 1)/2 + 1 + n = (n + 1)(n + 2)/2$ parameters (See the end of [34] for more technical details on the use of the Schwarzschild or Kerr metrics and compare to [9]). The combined use of the fundamental diagrams has also been illustrated by many explicit examples without any way to use the BGG formalism, even when dealing with constant coefficients. The main problem is that no one of the formulas involved could be used for spacetime or for {\bf any} other Lie group or Lie pseudogroup. We do believe that the origin of such a poor situation lies in the fact that the work of Spencer has not been recognized by the mechanical or physical communities because Spencer was not interested by physics or by any explicit computation as can be seen in the reference [20] in which the classical examples of the Introduction have not a single link with the remaining of the book. Another reason could be provided by the strange reaction of certain applied mathematicians for avoiding general formulas as in [40]. Ultimately, we point out the fact that the analogue of the Bianchi operator is of second order when $n = 4$ in the case of the conformal group, a difficult result confirmed by computer algebra [3, 38, 41].  \\  \\

\noindent
{\bf 5) REFERENCES} \\

\noindent
[1] Janet, M.: Sur les Syst\`{e}mes aux D\'{e}riv\'{e}es partielles, Journal de Math\'{e}matiques pures et Appmiqu\'{e}es, 3 (1920) 65-151.  \\
\noindent
[2] Pommaret, J.-F.: Gravitational Waves and Parametrizations of Linear Differential Operators, 2024,
https://doi.org/10.5772/intechopen.1000851 (https://doi.org/10.5772/intechopen.1000226).  \\
\noindent
[ 3] Pommaret, J.-F.: Electromagnetism and Gravitation: A Conformal Jigsaw Puzzle, \\
https://doi.org/10.4236/jmp.2025.169067.  \\  
\noindent
[4] Christiansen, S., Hu, K., Sande, E.: Poincar\'{e} Path Integrals for Elasticity, \\
https://doi.org/10.1016/j.matpur.2019.06.002 (arXiv: 1801.07058).  \\
\noindent
[5] Eastwood, M.: A Complex from Linear Elasticity, Proceedings of the 19th Czech Winter School on geometry and Physics (Srni, January 1999) Rendiconti del Circolo Matematico di Palermo, Serie II, Suppl. 63 (2000)pp. 23-29, http://dml.cz/dmlcz/701644.  \\
\noindent
[6] Eastwood, M.: Variations on the de Rham complex, Notices of the AMS, Volume 46, Number 11, 1999, pp. 1368-1376.  \\
\noindent
[7] Calabi, E.: On Compact Riemannian Manifolds with Constant Curvature I, Differential geometry, Proc. Symp. Pure Math. vol III, Amer. MMath. Soc. 1961, 155-180.  \\
\noindent
[8] Khavkine, I.: The Calabi Complex and Killing Sheaf Cohomology, Journal of geometry and Physics, 113, 2017, 131-169.  \\
\noindent
[9] Aksteiner, S., Andersson, L., B\"{a}ckdahl, T., Khavkine, I., Whiting. B.: Compatibility Complex for Black Hole Spacetimes, Communications in Mathematical Physics, 384, 2021, 1585-1614, https://doi.org/10.1007/s00220-021-04078-y.  \\
\noindent
[10] Hackl, K., Zastrow, U.: On the Existence, Uniqueness and Completeness of Displacements and Stress Functions in Linear Elasticity, J. of Elasticity, 19 (1988)3-23. \\
https://doi.org/10.1007/BF00041692 \\
\noindent
[11] Hackl, K., Yavari, A.: Differential complexes in Continuum Mechanics, Arch. Rational Mech. Anal., 216 (2015) 193-220, https://doi.org/10.1007/s00205-014-0806-1 (arXiv: 1307.1809).\\
\noindent
[12] Pommaret, J.-F.: Systems of Partial Differential Equations and Lie Pseudogroups, \\Gordon and Breach, New York, 1978 (Russian translation: MIR, Moscow,1983).\\
\noindent
[13] Pommaret, J.-F.: Partial Differential Equations and Group Theory, Kluwer (1994).\\
http://dx.doi.org/10.1007/978-94-017-2539-2.    \\
\noindent
[14] Pommaret, J.-F.: Partial Differential Control Theory, Kluwer, Dordrecht, 2001 (Zbl 1079.93001). ISBN: 978-94-010-3845-4  \\
\noindent
[15] Pommaret, J.-F.: Algebraic Analysis of Control Systems Defined by Partial Differential Equations, in "Advanced Topics in Control Systems Theory", Springer, Lecture Notes in Control and Information Sciences LNCIS 311, 2005, Chapter 5, pp. 155-223.\\
\noindent
[16] Pommaret, J.-F.:  From Kalman to Einstein and Maxwell: The Structural Controllability Revisited, https://doi.org/10.4236/apm.2025.159031.   \\
\noindent
[17] Spencer, D.C.: Overdetermined Systems of Partial Differential Equations, Bull. Am. Math. Soc., 75 (1965)1-114.\\
\noindent
[18] Vessiot, E.: Sur la Th\'{e}orie des Groupes Infinis, Ann. Sc. Ecole Norm. Sup., 20 (1903) 411-451.  \\
\noindent
[19] Pommaret, J.-F.: Deformation Theory of Geometric Objects, \\
https://doi.org/10.4236/apm.2026.168030.  \\     
\noindent
[20] Spencer, D.C., Kumpera, A.: Lie Equations, Princeton University Press, Princeton, 1972.   \\
\noindent
[21] Cosserat, E., \& Cosserat, F.: Th\'{e}orie des Corps d\'{e}formables, Herman, Paris, 1909. \\
\noindent
[22] Pommaret, J.-F.: Fran\c{c}ois Cosserat and the Secret of the Mathematical Theory of Elasticity, Annales des Ponts et Chauss\'ees, 82 (1997) 59-66.   \\
\noindent
[23] Pommaret, J.-F.:  Parametrization of Cosserat Equations, Acta Mechanica, 215 (2010) 43-55.\\
https://doi.org/10.1007/s00707-010-0292-y.  \\
\noindent
[24] Pommaret, J.-F.: Lie Pseudogroups and Mechanics, Gordon and Breach, New York, 1988.  \\
\noindent
[25] Teodorescu, P. P.: Dynamics of Linear Elastic Bodies, Editura Academiei, Bucuresti (Romania), 
Abacus Press, Tunbridge, Wells (England), 1975, 411 pp,  ISBN: 9780856260155.  \\ 
\noindent
[26] Pommaret, J.-F. (2012)  Spencer Operator and Applications: From Continuum Mechanics to Mathematical Physics, in "Continuum Mechanics-Progress in Fundamentals and Engineering Applications", Dr. Yong Gan (Ed.), ISBN: 978-953-51-0447--6, InTech (2012) Available from: \\
https://doi.org/10.5772/35607 .  \\
 \noindent 
 [27] Neff, P., Munch, I.: Curl bounds on SO(3), https://doi.org/10.1051/cocv: 2007050  \\
 \noindent
 [28] Neff, P. et al;: A structure-preserving  discretisation of SO(3)-rotations fields for finite Cosserat micropolar elasticity, https://doi.org/10.1016/j.cma.2026.179249  \\ 
\noindent
[29] Pommaret, J.F.: Differential Galois theory and Hopf Algebras for Lie Pseudogroups, \\
https://doi.org/10.3390/axioms14100729  \\
\noindent
[30] Weyl, H.: Space, Time, Matter, Dover, New York (1918, 1952).  \\
\noindent
[31] Macaulay, F.S.: The Algebraic Theory of Modular Systems, Cambridge University Press, 1916.  \\
\noindent
[32] Pommaret, J.-F.: Macaulay Inverse Systems Revisited, Journal of Symbolic Computation, 46 (2011) 1049-1069. (https://arxiv.org/abs/0902.2314). \\ 
\noindent 
[33] Pommaret, J.-F.: Macaulay inverse Systems and Cartan-K\"{a}hler Theorem, arXiv: 1411.7070.  \\
\noindent
[34] Pommaret, J.-F.: Homological Solution of the Lanczos Problems in Arbitrary Dimension, \\
https://doi.org/10.4236/jmp.2021.126053.  \\
\noindent
[35] Pommaret, J.-F.: General Relativity and Gauge Theory: Beyond the Mirror, \\
https://doi.org/10.4236/jmp.2026.174019.  \\   
\noindent
[36] Pommaret, J.-F.: Minimum Parametrization of the Cauchy Stress Operator, Journal of modern Physics, 12, 453-482. https://doi.org/10.4236/jmp.2021.124032.  \\
\noindent
[37] Pommaret, J.-F.:  The Mathematical Foundations of Elasticity and Electromagnetism Revisited, https://doi.org/10.4236/jmp.2019.1013104  \\  
\noindent  
[38] Pommaret, J.-F.: Bianchi Identities for the Riemann and Weyl Tensors, arXiv:1603.05030.  \\
Deformation Theory of Algebraic and Geometric Structures, Lambert Academic Publishing, 2016. ISBN: 978-3-330-00492-4 \\
\noindent
[39] Pommaret, J.-F.: How Many Structure Constants do Exist in Riemannian Geometry ?, \\
Mathematics in Computer Science, 16, 23, 2022. https://doi.org/10.1007/s11786-022-00546-3.  \\
\noindent
[40] Ciarlet, P.G., Gratie, L., Iosifescu, O., Mardare, C., Vallée, C.: Another Approach to the Fundamental Theorem of Riemannian Geometry by the Way of Rotation Fields, \\https://doi.org/10.1016/j.matpur.2006.10.009 \\
\noindent
[41] Pommaret, J.-F.: Gravitational Waves and the Foundation of Differential Geometry, In \\
"Advances in Mathematical research", Vol 35 (2024 ) 61-95, NOVA Science Publisher, New York.  \\

\end{document}